%% file: main.tex
\documentclass[aps,prl,twocolumn,longbibliography,floatfix,superscriptaddress]{revtex4-2}

\usepackage{amsmath,amssymb}
\usepackage{graphicx,braket}
\usepackage{tikz}
\usetikzlibrary{shapes.geometric}
\newcommand{\wstar}{\tikz[baseline=-0.55ex]\node[star,star points=5,star point ratio=2.4,draw=black,fill=white,line width=0.3pt,inner sep=0pt,minimum size=1.15ex]{};}
 
\usepackage[colorlinks=true,linkcolor=blue,citecolor=blue,urlcolor=blue]{hyperref}
\usepackage{booktabs}
\usepackage[normalem]{ulem}
\usepackage{xcolor,comment}
\usepackage{color}

\usepackage[T1]{fontenc}
\usepackage[utf8]{inputenc}
\usepackage{newtxtext}
 
\usepackage[percent]{overpic}
 
\usepackage{amsmath}
\usepackage{mathtools}
\usepackage{amsfonts}
\usepackage{bm}
\usepackage{amssymb}

\usepackage{newtxmath}
 
\usepackage{orcidlink}
 
\definecolor{MFcolor}{RGB}{200,70,160}   
\definecolor{NLcolor}{RGB}{65,125,185}   
\definecolor{TScolor}{RGB}{55,155,145}   
\definecolor{FAcolor}{RGB}{205,90,90}    
\definecolor{APcolor}{RGB}{80,165,105}   
\definecolor{APCOLOR}{RGB}{80,165,105}
\def\be{\begin{equation}}
\def\ee{\end{equation}}
\def\bea{\begin{eqnarray}}
\def\eea{\end{eqnarray}}

\newcommand{\papertitle}{Broad Hierarchy of Relaxation Times at the Edge of Ergodicity Breaking in the Imbrie Model}
 
\begin{document}
\let\origaddcontentsline\addcontentsline\renewcommand{\addcontentsline}[3]{}
\title{\papertitle}
\author{Ashirbad Padhan\,\orcidlink{0000-0002-5118-7982}}
\affiliation{Univ. Toulouse, CNRS, Laboratoire de Physique Th\'eorique, Toulouse, France}
\affiliation{Univ. Grenoble Alpes, CEA, IRIG-MEM-L\_Sim, Grenoble, France}
 
\author{Thibault Scoquart\,\orcidlink{0000-0002-0449-6344}}
\affiliation{Univ. Toulouse, CNRS, Laboratoire de Physique Th\'eorique, Toulouse, France}
 
\author{Fabien Alet\,\orcidlink{0000-0003-0802-6128}}
\affiliation{Univ. Toulouse, CNRS, Laboratoire de Physique Th\'eorique, Toulouse, France}
 
\author{Michele Filippone\,\orcidlink{0000-0003-1102-8335}}
\email{michele.filippone@cea.fr}
\affiliation{Univ. Grenoble Alpes, CEA, IRIG-MEM-L\_Sim, Grenoble, France}
 
\author{Nicolas Laflorencie\,\orcidlink{0000-0001-8634-1006}}
\email{nicolas.laflorencie@cnrs.fr}
\affiliation{Univ. Toulouse, CNRS, Laboratoire de Physique Th\'eorique, Toulouse, France}
 
\date{\today}
 
\begin{abstract}
Disorder averages can be deceptive, particularly near a localization transition where fluctuations across initial states, samples, and sites reveal the rich physics underlying ergodicity breaking. Here, building on GPU-accelerated Chebyshev propagation, we simulate the {\it exact} long-time evolution of the random mixed-field Ising
chain  --  Imbrie model -- up to $L=30$ spins ($\approx10^9$ states) and resolve the local dynamics at the level of each individual spin. This allows us to reveal at strong disorder $W$ a broad power-law distribution
$P(\tau_j)\propto\tau_j^{-z}$ of site-resolved characteristic time scales $\tau_j$, with
$1<z\le2$. At large $W$, typical $\tau_j$s are short
($\sim1/W$) and size-independent, down to $W_c\simeq5.5$. Below $W_c$, the typical $\tau_j$ grows exponentially with $L$, and the distribution keeps broadening, with a width in $\ln\tau_j$
 growing with $L$.
Near $W_c$, the coexistence of fast-relaxing and long-lived memory-retaining sites can produce an apparent ultraslow decay of the imbalance at intermediate times, mimicking slow thermalization even within the MBL regime. The proposed site-resolved dynamics thus offers a sensitive and direct probe of ergodicity breaking, readily accessible to current quantum simulators.
\end{abstract}
\maketitle
 
{\noindent\textbf{\textit{Introduction---}}} 
Understanding how, and under which conditions, isolated many-body systems reach
thermal equilibrium, or fail to, is a central objective of statistical physics,
for which the eigenstate thermalization hypothesis (ETH) provides a theoretical
framework~\cite{deutsch_quantum_1991,srednicki_chaos_1994,srednicki_approach_1999,rigol_thermalization_2008,polkovnikov_colloquium_2011}.
Identifying quantum many-body systems evading thermalization is therefore of
fundamental interest. In such a context, many-body localization (MBL)~\cite{basko_metalinsulator_2006,gornyi_interacting_2005,oganesyan_localization_2007,RevModPhys.91.021001},
the extension of Anderson localization (AL)~\cite{anderson_absence_1958,abrahams_50_2010}
to interacting systems, is a prominent mechanism to violate ETH, associated with emergent local integrals of motion~\cite{serbyn_local_2013,huse_phenomenology_2014,Imbrie_2016}.
Interactions between these conserved quantities give rise to unconventional
nonequilibrium behavior, including logarithmically slow entanglement
growth~\cite{znidaric_many-body_2008,bardarson_unbounded_2012,serbyn_universal_2013}
and power-law relaxation of local observables towards non-thermal
values~\cite{Vosk_rsrg_PRL_2013,huse_phenomenology_2014,serbyn_quantum_2014,serbyn_interferometric_2014,serbyn_loschmidt_2017,nandy_dephasing_2021},
thereby distinguishing MBL from AL.

On the ergodic side, near the MBL transition, slow transport and subdiffusive dynamics have been observed~\cite{bar_lev_absence_2015,Agarwal_griffiths_PRL_2015,Luitz_slow_PRB_2016,Znidaric_subdiff_PRL_2016,schulz_energy_2018,luitz_ergodic_2017,agarwal_rare_2017}, but their asymptotic nature remains unclear due to finite-size effects~\cite{bera_density_2017,doggen_many-body_2018,Bardarson_slow_PRB2019,weiner_slow_2019}.
This slow dynamics also makes the transition difficult to probe with quantum
simulators~\cite{schreiber_observation_2015,choi_exploring_2016,bordia_periodically_2017,luschen_observation_2017,bordia_probing_2017,lukin_probing_2019,leonard_probing_2023,hur_stability_2025,roushan_spectroscopic_2017,chiaro_direct_2022,li_manybody_2025,lunkin_multifractal_2026}.
Whether it ultimately leads to thermal equilibrium remains a challenge for
state-of-the-art numerics, and the stability of the
MBL phase is therefore still  debated~\cite{panda_can_2020,suntajs_quantum_2020,Suntajs_ergodicity_2020,chanda_time_2020,ABANIN2021168415,sels_dynamical_2021,kiefer_slow_2021,luitz_absence_2020,morningstar_avalanches_2022,sierant_challenges_2022,weisse_operator_2025}.
For instance, the ultraslow decay of the averaged imbalance observed numerically
suggests that a genuine MBL transition, if any, occurs at disorder
strengths larger than previously anticipated~\cite{doggen_many-body_2018,sierant_challenges_2022}, and is even consistent with the absence
of a transition~\cite{sierant_challenges_2022}.
 
The picture is not complete without a key ingredient of the MBL side of the
transition that shapes the long-time dynamics: many-body resonances, both
local~\cite{gopalakrishnan_low_2015,garratt_local_2021,haldar2026} and
system-wide~\cite{villalonga_eigenstates_2020,crowley_constructive_2022,biroli2024large-deviation,colbois_statistics_2024,laflorencie_cat_2025,padhan_long-range_2026}.
The latter, signalled by rare long-distance strong correlations and cat-like hybridizations of nearly degenerate eigenstates, can persist deep in the
localized regime~\cite{laflorencie_cat_2025}. Their tiny energy splittings imply extremely long time scales, which are
hardly visible in averaged probes such as the imbalance at intermediate
times~\cite{sierant_challenges_2022}. Whether such rare resonances
ultimately destabilize ergodicity breaking remains debated; a necessary
first step is to identify where, and on which time scales, they leave
a dynamical fingerprint.

\begin{figure*}
    \centering
\includegraphics[width=\textwidth]{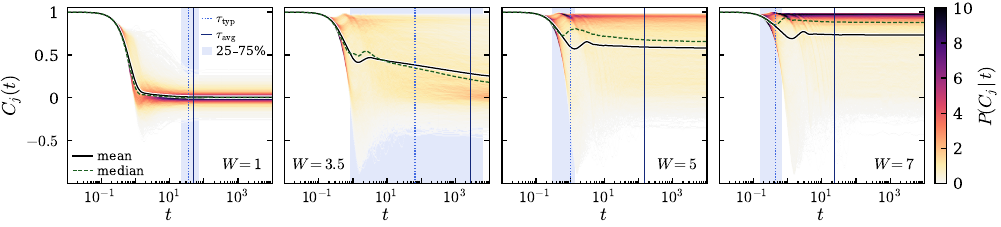}
\caption{\textbf{Broad, strongly heterogeneous local relaxation.} Dynamics of the site-resolved autocorrelators $C_j(t)$ of the Imbrie model
Eq.~\eqref{eq:Hamiltonian}. The probability density $P(C_j|\,t)$ of the
autocorrelator time traces is extracted from 6600 individual trajectories
(300 random samples with $L=22$ spins) initialized with random initial
product states in the $z$-basis. Four representative disorder strengths
$W=1,\,3.5,\,5$ and $7$ are shown across the ergodic-to-MBL transition.
The solid black and dashed green lines show the mean and median behaviors,
$C_{\rm avg}(t)$ and $C_{\rm med}(t)$, respectively. The vertical solid black line marks the average relaxation time $\tau_{\rm avg}$, which in the MBL regime is dominated by the cutoff $\tau_{\max}$ (see text). The vertical dotted blue line
marks the typical relaxation time $\tau_{\rm typ}$, and the shaded blue
area shows the central $50\%$ of the $\tau_j$ distribution. Their
discrepancy showcases the absence of self-averaging of trajectories in the
MBL regime.}

\label{fig:fig1}
\end{figure*}

In this work, we address this key question by monitoring the time evolution at
the microscopic level. This allows us to show that site-resolved dynamics
of disordered interacting quantum systems provides a sharp, experimentally
accessible probe of thermalization breakdown at the onset of MBL.
To do so, we introduce \textit{site-resolved relaxation times} $\tau_j$,
defined as the time at which the local autocorrelator $C_j(t)$ converges
to its stationary value. Their distribution
$P(\tau_j)$ contains crucial information, capturing 
broad hierarchies of 
characteristic time scales otherwise obscured
by spatially averaged observables. 
Indeed, global probes like the imbalance
wash out markedly different behaviors: some spins quickly
lose memory of their initial state, while others, pinned by strong local
fields or involved in slow resonances, retain it over much longer times. An apparently slow decay of the imbalance may thus
reflect a broad superposition of local time scales rather than uniformly slow
relaxation, which could explain part of the controversy surrounding its
interpretation~\cite{luschen_observation_2017,doggen_many-body_2018,Bardarson_slow_PRB2019,weiner_slow_2019,sierant_challenges_2022}.

Compared to global probes, site-resolved dynamics has received comparatively little
attention in MBL studies~\cite{haldar2026}. Broad distributions of local time scales were reported for
on-site entanglement~\cite{Artiaco_heterogeneity_PRB2022}, local
correlations~\cite{herbrych2022}, and even within a single Floquet disorder
realization~\cite{bera_inhomogeneous_2024}, while averaged stretched-exponential
decays have been attributed to such heterogeneity~\cite{long_phenomenology_2023,Haldar_slow_PRB2025}.
These studies, however, face either strong finite-size and initial-state
effects together with hydrodynamic contributions from conserved
magnetization in the XXZ chain~\cite{sierant_challenges_2022,prasad_initial_2022},
or a purely stroboscopic time resolution in Floquet models, which can
hide fast single-site responses.
 
A more generic testbed is then provided by the random mixed-field Ising chain, whose localization properties rest on rigorous mathematical footing~\cite{Imbrie_2016,Imbrie_PRL,deroeck_absence_2024}, regular Hilbert-space
structure~\cite{Tarzia2020,roy_exact_2019,roy_fock-space_2020,Roy_Imbrie,PhysRevB.104.024202,Roy_Imbrie2,scoquart_role_2024,roy_fock-space_2025,scoquart_scaling_2025,saha2026statisticsfockspacecorrelationlengths} and absence of conserved local density, which all together reduce finite-size, finite-time and initial-state effects. By pushing exact long-time simulations to unprecedented system sizes of up to $L=30$ spins, we investigate the local dynamics of this model across the ergodic-to-MBL transition. We find that typical $\tau_j$s grow with system size throughout the ergodic regime and sharply become size-independent at the onset
of MBL, which we estimate at $W_c\gtrsim 5.5(5)$.
In the MBL regime, $\tau_j$ obeys a broad power-law distribution $P(\tau_j)\propto\tau_j^{-z}$ with $1<z\leq2$, approaching 
$z=2$ at strong disorder,  controlled by single-site localized dynamics.
The variance of $\ln\tau_j$, controlling the {\it typical} distribution of  relaxation times, is strongly enhanced in
the transition region, where broad time-scale fluctuations underlie the
ultraslow decay of the averaged imbalance.  

Our results establish the rich local dynamics as a sensitive probe of MBL,
and provide guidance for observations in quantum simulation
experiments~\cite{schreiber_observation_2015,choi_exploring_2016,bordia_periodically_2017,lukin_probing_2019,leonard_probing_2023,hur_stability_2025,roushan_spectroscopic_2017,chiaro_direct_2022,li_manybody_2025,lunkin_multifractal_2026}. They also offer site-resolved, time-domain microscopic support for
phenomenological resonance models of ergodicity restoration in the MBL
regime, which are often formulated in the frequency (energy)
domain~\cite{crowley_constructive_2022,long_phenomenology_2023,garratt_local_2021,garratt_resonant_2022}.
 
\vskip 0.15cm
\noindent{\textbf{\textit{The Imbrie model---}}} We consider the random mixed-field Ising chain introduced by Imbrie~\cite{Imbrie_2016,Imbrie_PRL}
\begin{equation}
{{H}}=
\sum_{j=1}^{L}
\left(
\Delta^{\phantom z}_j \sigma_j^z\sigma_{j+1}^z
+h^{\phantom z}_j\sigma_j^z
+\Gamma\sigma_j^x
\right)\,,
\label{eq:Hamiltonian}
\end{equation}
with periodic boundary conditions and $\sigma_j^{x,z}$ the Pauli matrices acting on site $j$. We use the parameters commonly adopted in the literature~\cite{ABANIN2021168415,Roy_Imbrie,Roy_Imbrie2,biroli2024large-deviation,Pedro_Imbrie,Roy_Krylov}: the transverse field sets the energy scale $\Gamma=1$, while the longitudinal fields $h_j$ and Ising couplings $\Delta_j$ are independently drawn from uniform distributions over $[-W,W]$ and $[0.8,1.2]$, respectively. 

In contrast with the XXZ case~\cite{pal_many-body_2010,luitz_many-body_2015}, Eq.~\eqref{eq:Hamiltonian} does not conserve the total magnetization. The disorder strength $W$ favors localization, while the transverse field drives Larmor precession, and Ising interactions enable many-body resonances. 
Their competition controls the transition between ergodic and MBL behavior. Numerical studies at accessible system sizes ($L\le 16$) place the ergodic-to-MBL crossover at $W^*\simeq3.5$~\cite{ABANIN2021168415, Tarzia2020, PhysRevB.104.024202, Roy_Imbrie, Roy_Imbrie2, Pedro_Imbrie, Roy_Krylov, saha2026statisticsfockspacecorrelationlengths}, even though this value may suffer from  finite-size drifts~\cite{Piotr_Floquet,biroli2024large-deviation}.

\vskip 0.15cm
{\noindent\textbf{\textit{Site-resolved dynamics---}}} The central object of this work to characterize out-of-equilibrium dynamics at the site-resolved level is the local autocorrelator
\be
C_j(t)=\langle \Psi_0|\sigma^z_j(t)\,\sigma^z_j|\Psi_0\rangle\,,
\ee
where $|\Psi_0\rangle$ is a random product state in the $\sigma^z$ basis.
Starting from $C_j(0)=1$, each $C_j(t)$ relaxes towards a long-time value
$C_j^{\rm LT}$, which, for infinite-temperature initial states, vanishes
(up to finite-size corrections) in the ergodic regime and remains finite in the
MBL regime.
Their spatial average $C(t)=\sum_{j=1}^{L}C_j(t)/L$ 
is the generalized spin-imbalance associated with the initial spin configuration for a given disorder configuration~\cite{schreiber_observation_2015,luschen_observation_2017,luitz_long_2016,mierzejewski_universal_2016,doggen_many-body_2018,sierant_challenges_2022,Roy_Imbrie,Roy_Imbrie2}. We obtain exact results for $C_j(t)$ up to long times $t=10^4$ for $L=28$ (for $W=5$ and $L=30$ up to $t=10^3$) using Chebyshev propagation on GPU, see Supplemental Material (SM)~\cite{SM}.
 
Figure~\ref{fig:fig1} illustrates the strong diversity of behaviors for $C_j(t)$ upon increasing the disorder strength across the ergodic-to-MBL transition.
Deep in the ergodic regime ($W=1$), the typical trajectories of local autocorrelators $C_j(t)$  follow the averaged behavior $C_{\mathrm{avg}}(t)$.
They rapidly relax to a stationary long-time value $C^{\rm LT}\rightarrow0$, showcasing the fast loss of memory of the initial state.  Upon increasing disorder ($W=3.5$, still on the ergodic side), the averaged trajectory $C_{\rm avg}(t)$ quickly ceases to be representative of the wide range of individual relaxation behaviors. No typical behavior can be
identified, and a significant fraction of trajectories does not reach a stationary value within the maximal simulation time $t_{\rm max}=10^4$ (non-converged sites are discussed in SM~\cite{SM}).
However, the situation qualitatively changes when approaching the localized regime ($W\gtrsim 5$), where trajectories acquire a local relaxation behavior towards non-thermal values $C^{\rm LT}>0$, signaling memory of the initial state. Typical trajectories start to deviate strongly from the average one. At long times, $C_{\rm avg}^{\rm LT}<C^{\rm LT}_{\rm med}$: a few atypical
sites that lose their memory pull the mean down, while most sites remain non-ergodic. This discrepancy widens at stronger disorder ($W=7$).

\vskip 0.15cm
{\noindent\textbf{\textit{Tracking spin dynamics with local time scales---}}} The strong dynamical heterogeneity showcased in Fig.~\ref{fig:fig1} is blurred by site or disorder averaging. It calls for a unifying site-resolved diagnostic, as unbiased as possible, allowing one to quantitatively distinguish fast, slow and non thermalizing dynamics.
For this, we introduce a notion of local relaxation times $\tau_j$: we declare a site {\it relaxed} at time $\tau_j$ when $C_j(t)$  reaches a value sufficiently close to its long-time value $C_j^{\rm LT}$  for a long time window before the maximal simulation time $t_{\rm max}$, see End Matter. We have compared various definitions of these relaxation times in the SM~\cite{SM}, which all lead to quantitatively similar conclusions. 
It is worth stressing that the obtained $\tau_j$ make no assumption on the functional form of $C_j(t)$ itself, which as we discuss later in the case of imbalance, could result in fit-window bias.
Such a site-resolved time scale $\tau_j$ must be distinguished from the Thouless~\cite{serbyn_thouless_2017,schiulaz_thouless_2019,suntajs_quantum_2020,sierant_thouless_2020}
and Heisenberg~\cite{schiulaz_thouless_2019,sierant_thouless_2020} times,
which are both global, system-wide time scales. 
 
\begin{figure}[t!]
\centering
\includegraphics[width=\columnwidth]{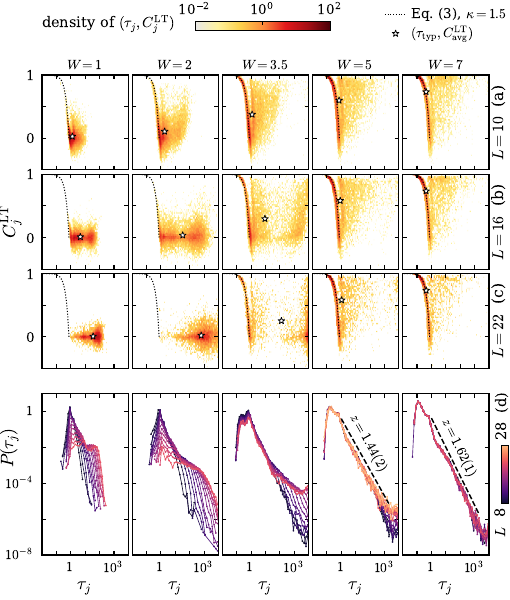}
\caption{{\bf Relaxation times and residual memory of individual spins.}
Statistics of the site-resolved relaxation times $\tau_j$.
(a)--(c) Joint distribution $P(\log_{10}\tau_j,C_j^{\rm LT})$  ($C_j^{\rm LT}$ is the average of $C_j(t)$ over $t\in[9\times10^3,10^4]$), shown for $L=10$, $16$ and $22$ and $W=1,2,3.5,5,7$ (top color bar).
Dotted lines: single-site arch, Eq.~\eqref{eq:arch}, with $\kappa=1.5$, see End Matter (EM).
Stars: $(\tau_{\rm typ},C^{\rm LT}_{\rm avg})$ of each panel, with $\tau_{\rm typ}=\exp\langle\ln\tau_j\rangle$ and $C^{\rm LT}_{\rm avg}$ the average of $C_j^{\rm LT}$ over all sites and samples.
(d) Distribution $P(\tau_j)$ for all available sizes, $L=8$--$22$ ($L=8$--$28$ at $W=5$); color encodes $L$ (bottom color bar). Dashed lines: power laws $P(\tau_j)\propto\tau_j^{-z}$ fitted over $\tau_j\in[2,10^3]$ and averaged over $L\geq21$.}
\label{fig:fig2}
\end{figure}

In Fig.~\ref{fig:fig2} (a-c), we show the joint  distribution of the long-time values of the site-resolved autocorrelators $C_j^{\rm LT}$ and their associated relaxation times $\tau_j$ for various  disorder strengths and system sizes, including those considered in Fig.~\ref{fig:fig1}. 
Deep in the ergodic regime ($W\leq2$), we observe the clear accumulation of long-time values around zero when increasing system size. The suppression of $C_j^{\rm LT}$ is accompanied by the simultaneous drift of relaxation times to larger values, consistent with ergodic dynamics~\footnote{As shown in Ref.~\cite{Roy_Imbrie2}, the overlap of the local $\sigma^z$ operators with the Hamiltonian~\eqref{eq:Hamiltonian} -- a conserved quantity -- implies for the autocorrelators an initial exponential decay followed by a power-law decay $C(t)\propto t^{-\alpha}$, with $\alpha\leq1/2$.}.

In most panels, a sharp parabolic arch emerges from the top-left corner
($C_j^{\rm LT}\to1$, $\tau_j\to0$), which follows from simple single-site
dynamics (see End Matter):
\be
C_j^{\rm LT}=1-\left(\frac{2\Gamma\tau_j}{\kappa}\right)^2\,,
\qquad 0\le\tau_j\le\frac{\kappa}{2\Gamma}\,,
\label{eq:arch}
\ee
with $\kappa\simeq1.5$~\footnote{$\kappa=\Omega_j\tau_j$ is fixed by our
convergence criterion for an isolated spin precessing at frequency
$\Omega_j$, slightly below the quarter period $\pi/2$ (see EM). A fit of
the one-body approximation gives $\kappa=1.485$, within $1\%$ of this value.}.
The arch connects two limits. Off-resonant spins, whose local
longitudinal field strongly exceeds $\Gamma$, barely move: they keep the
memory of their initial orientation, $C_j^{\rm LT}\to1$, and reach this
value fast, $\tau_j\sim1/W$. Resonant spins, whose local field is
$\lesssim\Gamma$, flip fully, $C_j^{\rm LT}\approx0$, on the longest
one-body time $\tau_j=\kappa/2\Gamma$.
On the ergodic side ($W\lesssim2$), the arch gradually fades away as $L$
grows, as spins hybridize with an increasingly large environment and relax
towards $C_j^{\rm LT}\simeq0$. At $W=3.5$, such single-site dynamics coexists with more complex many-body structures spread over the
$(\tau_j,C_j^{\rm LT})$ plane, and single-site resonances are progressively absorbed by the slower thermalizing dynamics as $L$
increases. This absorption ceases for $W\gtrsim5$, where the joint distribution of $\tau_j$ and $C_j^{\rm LT}$ becomes
essentially independent of the system size and the single-body arch remains unchanged upon increasing $L$. The coordinates of the typical relaxation time and long-time value $(\tau_{\rm typ},C^{\rm LT}_{\rm avg})$, marked by $\wstar$-labels in each panel of Fig.~\ref{fig:fig2} (a-c), also highlight this evolution and the clear absence of typicality in the transition regime. Above $W\geq5$, the typical behavior lies within the single-site arch at nearly $L$-independent positions. In this
regime, which we identify as the MBL phase, the fraction of sites described by one-body dynamics becomes independent of $L$ and grows with $W$, see EM, Fig.~\ref{fig:onebody}~(c). One should also emphasize that at strong disorder, these dominant fast sites coexist with slower ones, which relax over several decades in time, but to nonthermal values $1>C_j^{\rm LT}>0$.

\begin{figure}[t]
  \centering
  \includegraphics[width=\columnwidth]{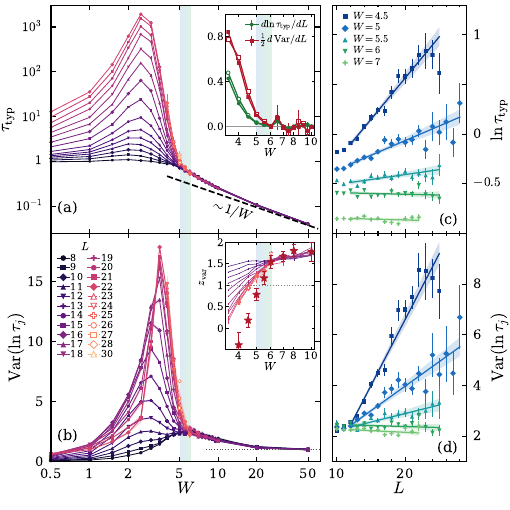}
  \caption{{\bf{Exponential growth and broadening of local time scales.}} (a) Typical relaxation time $\tau_{\rm typ}=\exp\langle\ln\tau_j\rangle$ versus $W$ for $L=8$--$30$ (open symbols, dashed lines:
$L\geq23$; nonconverged sites excluded; $L=30$: $t_{\max}=10^3$, nonconverged sites set to $t_{\max}$). Dashed line: $\sim1/W$.
Inset: growth rates $d\ln\tau_{\rm typ}/dL$ and $\frac12\,d{\rm Var}(\ln\tau_j)/dL$ from linear fits on $L\geq12$ (nonconverged sites
excluded, filled, or set to $t_{\max}$, open).
(b) ${\rm Var}(\ln\tau_j)$; dotted line: one-body limit ${\rm Var}=1$. Inset: tail exponent $z_{\rm var}$ from ${\rm Var}(\ln\tau_j)$,
modelling $P(\tau_j)$ as a one-body peak plus a power law $\tau_j^{-z}$ above $\tau_c=W/\Gamma^2$, see~\cite{SM}, for $L=12$--$28$; stars:
$L\to\infty$ extrapolation (fit $z_\infty+q/L$, $L\geq12$).
(c) $\ln\tau_{\rm typ}$ and (d) ${\rm Var}(\ln\tau_j)$ versus $L$ for $W=4.5$--$7$, with linear fits on $L\geq12$ ($2\sigma$ bands): both grow
with $L$ only for $W<6$. Shaded bands in (a), (b): transition region $W_{\rm c}=5.5(5)$, coloured from $W=5$ to $W=6$ as in (c), (d). Error bars: bootstrap over samples.}
  \label{fig:fig3}
\end{figure}

\vskip 0.15cm
{\noindent\textbf{\textit{A broad distribution of local relaxation times---}}}  
The panels of Fig.~\ref{fig:fig2}(d) display the gradual development of a power-law tail in $P(\tau_j)$ with increasing disorder. At $W=1$, the fast peak at $\tau_j\sim  1$ progressively depletes as $L$ increases, giving way to a slow hump with a size-dependent cutoff. For $W=2$--$3.5$, a broad tail begins to emerge: its short-time part becomes size-independent, while its far end continues to extend with increasing $L$. For $W\geq 5$, $P(\tau_j)$ becomes size-independent and exhibits a power-law tail spanning three decades,
\begin{equation}
P(\tau_j)\propto\tau_j^{-z},
\label{eq:Ptau}
\end{equation}
where $1<z\leq 2$, with $z$ increasing with $W$.
 
This heavy-tailed distribution has direct consequences for the local
relaxation time scales. Since $z<2$ at all disorder strengths studied
here (approaching 2 at strong disorder), the mean relaxation time
$\tau_{\rm avg}=\langle\tau_j\rangle\propto\tau_{\max}^{2-z}$
($\propto\ln\tau_{\max}$ at $z=2$) is controlled by the upper (IR) cutoff
$\tau_{\max}$ set by the slowest relaxation processes. It is therefore not a meaningful time scale.
In contrast, the typical time $\tau_{\rm typ}=\exp\langle\ln\tau_j\rangle$
is insensitive to this IR cutoff as long as $z>1$, and diverges only as
$z\to1^+$.
 
Figure~\ref{fig:fig3} shows how both $\tau_{\rm typ}$ and ${\rm Var}(\ln\tau_j)$ evolve with $W$ and system size, up to $L=30$. We observe a striking, sharp qualitative change around $W\approx 5.5$, above which both $\tau_{\rm typ}$ and ${\rm Var}(\ln\tau_j)$ become independent of the system size, consistent with a tail exponent $z>1$. At weaker disorder, instead, both quantities increase abruptly with $L$,
presumably exponentially, consistent with a typical time and a variance
controlled by the upper (IR) cutoff, i.e.\ with a proliferation of slow
sites dominating the dynamics. Note that the scale $W\approx5.5$ at which
local time scales become size-independent lies well above the usual
finite-size estimate $W^*\simeq3.5$ of the ergodic--MBL crossover: in the
intermediate window $W^*\lesssim W\lesssim5.5$, eigenstate probes look
localized at accessible $L$~\cite{biroli2024large-deviation}, while slow sites still proliferate with
system size.\\

\vskip 0.15cm
{\noindent\textbf{\textit{Tail exponent and resonances---}}} This sharp change at $W\approx 5.5$ in the local time scales can also be seen directly from the tail exponent $z$. For a pure power law, one would expect $\langle {\ln\tau_j}\rangle =\ln\tau_{\min}+1/(z-1)$ and ${\rm Var}(\ln\tau_j)=(z-1)^{-2}$. However, the numerically measured $P(\tau_j)$ is not a genuine power law over the whole range of times: at strong disorder,
most sites relax on one-body times $\tau_j\lesssim1$, and only a finite fraction forms the algebraic tail (see Fig.~\ref{fig:fig2} (d) and SM~\cite{SM}).
We can nevertheless extract $z$ from the variance by modeling $P(\tau_j)$
as two parts: a fast part, $\tau_j\leq\tau_c=W/\Gamma^2$, whose weight and
moments of $\ln\tau_j$ are taken directly from the data, and a power-law
tail $\tau_j^{-z}$ for $\tau_c\leq\tau_j\leq t_{\max}$. Matching the
measured ${\rm Var}(\ln\tau_j)$ then fixes a unique $z_{\rm var}$
(see SM~\cite{SM}).
Since it uses the whole distribution rather than a fitting window, it is more robust than a direct fit of the tail. Changing the onset of the slow tail $\tau_c$ by a factor of two shifts $z_\infty$ by less than its error bar for $W\geq5$, and leaves the crossing $z_\infty=1$ between $W=5$ and $5.5$ unchanged.
The result, shown in the inset of Fig.~\ref{fig:fig3}(b), is fully consistent with $z\to 2$ in the strong-disorder regime (corresponding to trivial single-site dynamics~\cite{Imbrie_2016,crowley_constructive_2022,long_phenomenology_2023}), while $z\to 1$ is approached in the range $5\le W\le 6$. Together with the critical scaling observed in Figs.~\ref{fig:fig3} (c-d), this identifies a rather sharp dynamical transition in the Imbrie model, Eq.~\eqref{eq:Hamiltonian}, at $W_c\approx 5.5(5)$.

The algebraic tail, Eq.~\eqref{eq:Ptau}, mirrors the low-frequency divergence of the spectral function of $\sigma^z_j$, $S(\omega)\propto\omega^{-1+\theta}$, which counts resonances in the localized regime~\cite{garratt_local_2021,crowley_constructive_2022}.
Using $\tau\sim1/\omega$~\footnote{This assumes that
$\tau_j$ is set by the slowest frequency of site $j$, and that the relaxation amplitude $1-C_j^{\rm LT}$ of the slow sites does not depend strongly on $\tau_j$, which is perfectly supported by the data: for $W\geq5$ the mean amplitude depends very  weakly on $\tau_j$.}, one obtains $z=1+\theta$, where
$\theta=1-\zeta/\zeta_c$ is the resonance-density
exponent~\cite{crowley_constructive_2022,long_phenomenology_2023,vanoni_resonance_2026}.
Here $\zeta$ is the localization length of the local integrals of motion
(l-bits)~\cite{serbyn_local_2013}, which sets the decay $e^{-r/\zeta}$ of
their effective couplings with distance $r$, and $\zeta_c=1/\ln2$ is the
value at which this decay is exactly compensated by the $2^r$
configurations within distance
$r$~\cite{garratt_local_2021,garratt_resonant_2022}.
Thus $z\to2$ ($\theta\to1$, $\zeta\ll\zeta_c$) at strong disorder
corresponds to trivial single-site dynamics, whereas $z\to1$
($\theta\to0$, $\zeta\to\zeta_c$) marks the proliferation of resonances,
one possible criterion for the instability of the localized phase~\cite{de_roeck_stability_2017,thiery_many-body_2018}.
 
Whether $\theta$ vanishes continuously at the
transition or remains finite~\cite{crowley_constructive_2022,vanoni_resonance_2026} is an open question. Our data [inset of Fig.~\ref{fig:fig3} (b)] show
$z\sim1.5$ at $W=6$, where $\tau_{\rm typ}$ barely grows [Fig.~\ref{fig:fig3}(c)], and seem to indicate $z\to1$ on the ergodic side of the transition, $W\lesssim 5$, which would be consistent with a jump of $z$ at the transition.
\begin{figure}[t!]
\centering
\includegraphics[width=\columnwidth]{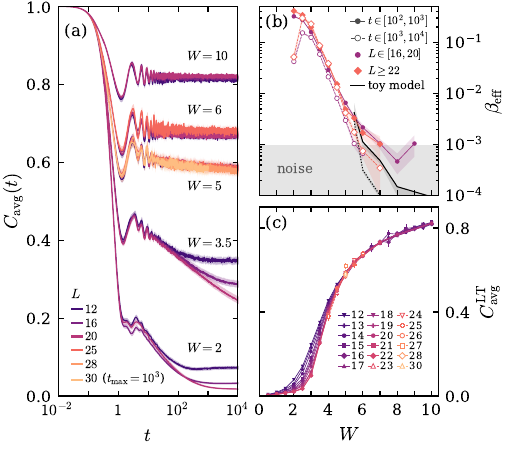}
\caption{{\bf Slow imbalance decay from a superposition of local time scales.}
Average imbalance $C_{\rm avg}(t)$, {\it i.e.} the autocorrelators $C_j(t)$
averaged over sites, samples, and initial states.
(a) $C_{\rm avg}(t)$ for several $L$ and $W$; shaded bands: $\pm1$
standard error.
(b) Effective decay exponent $\beta_{\rm eff}$ from fits
$C_{\rm avg}\propto t^{-\beta_{\rm eff}}$ on $t\in[10^2,10^3]$ (filled)
and $[10^3,10^4]$ (open), for $16\leq L\leq20$ (circles) and $L\geq22$
(diamonds). Black lines: two-population toy model, Eqs.~\eqref{eq:TM} and \eqref{eq:betaeff}, with no free
parameter (see SM~\cite{SM}), for $t\in[10^2,10^3]$ (solid) and $[10^3,10^4]$ (dotted). Grey area:
noise level of the fits.
(c) Long-time value $C_{\rm avg}^{\rm LT}$ versus $W$ (open symbols:
$L\geq23$).}
\label{fig:fig4}
\end{figure}

\vskip 0.15cm
 
{\noindent\textbf{\textit{Slow relaxation of the imbalance revisited---}}} The site-resolved analysis offers a microscopic understanding  on the observation of ultraslow imbalance dynamics~\cite{doggen_many-body_2018,sierant_challenges_2022} through the coexistence of fast and slow individual spin dynamics.  Figure~\ref{fig:fig4} (a) and (c) show that finite-size effects in $C_{\rm avg}(t)$ at long time become negligible above $W\approx 5$, while its slow decay nevertheless persists. Fitting this apparent decay to an effective power law, $C_{\rm avg}\propto t^{-\beta_{\rm eff}}$ (as performed {\it e.g.} in ~\cite{sierant_challenges_2022}) [Fig.~\ref{fig:fig4}(b)], we find that $\beta_{\rm eff}$ reaches the noise level (i.e., $\beta_{\rm eff}$ becomes practically indistinguishable from zero) around $W\simeq 7$ in the time window $t\in[10^2,10^3]$, whereas this occurs already around $W\simeq 6$ in the later window $t\in[10^3,10^4]$. This systematic shift indicates that the apparent transition drifts towards weaker disorder as the observation time increases. This residual decay follows directly from the local picture, as we show in the SM~\cite{SM} with a simple two-population toy-model. The vast majority of spins, including all those with one-body dynamics, have reached their long-time value $C_j^{\rm LT}$ by $t\sim10$. Only the
spins in the tail of $P(\tau_j)$ keep relaxing. Each of these slow sites, which decays from $C_j(0)=1$ to its own $0 < C_j^{\rm LT} < 1$, can be modeled as
\be 
C_j(t)=C_j^{\rm LT}+(1-C_j^{\rm LT})\cos\left(\Omega_jt\right),
\label{eq:TM}
\ee 
with $P(\Omega)\propto\Omega^{z-2}$. The (site and disorder) averaged imbalance reaches a plateau $C_{\rm avg}^{\rm LT}$, the average of all the $C_j^{\rm LT}$, plus a small component carried by the slow sites alone, weighted by their relaxation amplitudes $1-C_j^{\rm LT}$ and decaying as $t^{-(z-1)}$ (the average of the cosines decays with such a power law, see SM~\cite{SM}). A fit of the whole signal, however, measures its logarithmic slope,
\begin{equation}
\beta_{\rm eff}=-\frac{d\ln C_{\rm avg}(t)}{d\ln t}=(z-1)\,\frac{C_{\rm avg}(t)-C_{\rm avg}^{\rm LT}}{C_{\rm avg}(t)},
\label{eq:betaeff}
\end{equation}
{\it i.e.} the tail exponent diluted by the fraction of the signal that is still decaying. The plateau dominates, so $\beta_{\rm eff}$ is small, and it decreases as the decaying part dies out, which is the drift of Fig.~\ref{fig:fig4} (b). With all inputs measured [the slow sites and their $C_j^{\rm LT}$, and $z$ from the inset of Fig.~\ref{fig:fig3} (b)], the model reproduces the order of magnitude of $\beta_{\rm eff}$ and its drift from $W=5.5$ to $10$ (black lines in Fig.~\ref{fig:fig4} (b), see also~\cite{SM}).
A residual decay of $C_{\rm avg}(t)$ is thus naturally explained by a size-independent tail of slow, partially relaxing sites on top of a vast majority of converged ones, without invoking a slow approach to thermalization. This mixture makes the change of regime hard to locate from the averaged imbalance alone, whereas the site-resolved $\tau_j$ pinpoint it sharply.


\vskip 0.15cm
{\noindent\textbf{\textit{Conclusions---}}} 
By following each spin dynamics exactly for the Imbrie model up to $L=30$ spins, we showed that the local relaxation times $\tau_j$ give a sharp and direct view of ergodicity breaking, which averaged observables hide. On the localized side, $P(\tau_j)$ becomes independent of system size, with a power-law tail $\tau_j^{-z}$, with $1<z\leq2$, carried by a few percent of resonant sites. On the ergodic side, both the typical time and the spread of $\ln\tau_j$ grow with $L$. The change between the two happens over a narrow window and gives a transition at $W_c=5.5(5)$, where $z$ approaches $1$, {\it i.e.} where resonances proliferate. Through $z=1+\theta$, this tail exponent is the resonance-density exponent
of resonance
models~\cite{crowley_constructive_2022,long_phenomenology_2023,garratt_local_2021,garratt_resonant_2022},
which are phenomenological and formulated in the frequency (energy)
domain. Here, instead, $\theta$ is obtained microscopically and
quantitatively, directly in the time domain, from the exact dynamics of
individual spins.

This local picture also provides a key ingredient for the interpretation of the ultraslow imbalance decay that has fuelled the debate on the stability of MBL~\cite{doggen_many-body_2018,sierant_challenges_2022,sierant_many-body_2025}. In the localized regime this decay does not point to a slow approach to equilibrium. It rather showcases the dilute signal of a few slow, partially relaxing sites on top of a vast majority of spins that keep a nonthermal memory of their initial state. Fits of the averaged imbalance therefore yield an effective exponent that depends on the time window, and they place the transition at disorder strengths that drift with the observation time. The site-resolved times do not suffer from this problem.
 
For the Imbrie model, our results provide numerical support at accessible sizes for the stable localized phase established rigorously~\cite{Imbrie_2016}. They also turn the resonance exponent $\theta=z-1$ into a directly measurable quantity.

 Site-resolved dynamics is within reach of current quantum simulators with single-site readout, from quantum-gas microscopes~\cite{choi_exploring_2016,lukin_probing_2019,leonard_probing_2023} to superconducting~\cite{roushan_spectroscopic_2017,chiaro_direct_2022,li_manybody_2025} and other platforms~\cite{hur_stability_2025}. Although the far tail of $P(\tau_j)$ lies beyond their coherence times, almost all sites in the MBL regime converge by $t\sim10^2$, making the map of $(\tau_j,C_j^{\rm LT})$ and the onset of the tail directly accessible, a first step toward an experimental test of the theory of MBL breakdown by many-body resonances. We hope this work will motivate such measurements in the near future.
 
\vskip 0.15cm
{\noindent\textbf{\textit{Acknowledgments---}}} We thank Francesco Poggio for  discussion and help with preliminary simulations at the early stages of this work. This work has been partly supported by the EUR grant NanoX No. ANR-17-EURE0009 in the framework of the ``Programme des Investissements d'Avenir'', is part of HQI initiative (www.hqi.fr) and is supported by France 2030 under the French National Research Agency award number ANR-22-PNCQ-0002. This work is also supported by the ANR research grant ManyBodyNet No. ANR-24-CE30-5851, and also benefited from the support of the Fondation Simone et Cino Del Duca. M.F. also acknowledges support from  EPiQ ANR-22-PETQ-0007 from the same funding agency. 
We acknowledge the use of HPC resources from CALMIP (grants 2024-P0677) and GENCI (project A0170500225).
We also acknowledge the use of Claude Code (Anthropic) for assistance in coding, data analysis, plotting scripts, and structuring the Supplemental Material.


\vskip 0.15cm
{\noindent\textbf{\textit{Data availability---}}} The data supporting this study consist of the
site-resolved autocorrelators $C_j(t)$ of $\simeq3.2\times10^5$ samples
($\simeq3.9\times10^6$ time traces of 3001 points each, $L=8$--$30$),
amounting to $\simeq50$\,GB, together with the derived relaxation times and
long-time values ($\simeq1$\,GB). These data are available
from the authors upon reasonable request.

\bibliography{imbrie}
\newpage
\begin{center}
    \bfseries\Large End Matter
\end{center}

\section{Quench protocol and numerics}
\label{sec:quench}
For each sample, we draw a random configuration of bonds and fields $\{\Delta_j\,,h_j\}$ in the Imbrie Hamiltonian Eq.~\eqref{eq:Hamiltonian}, with $\Gamma=1$, and we choose an initial state $|\psi_0\rangle$ as a product state in the
$\sigma^z$ basis whose spin orientations $s_j=\pm1$ are drawn at random with equal probability; all $L$ sites of a sample are used. Random
product states sample the whole spectrum, so that averages over samples correspond to infinite temperature. 
 
The time-evolved state
$|\psi(t)\rangle=e^{-iHt}|\psi_0\rangle$ is propagated in the full Hilbert space of dimension $2^L$ (no conserved quantity except the total energy), with a Chebyshev
expansion of $e^{-iH\delta t}$~\cite{TalEzer1984,kosloff_time-dependent_1988,leforestier_comparison_1991,kosloff_propagation_1994,weisse_kernel_2006,Fehske2008Computational} whose truncation error is fixed in advance below $10^{-13}$ per run, 
using a matrix-free product $H|\psi\rangle$, on CPUs for $L\leq24$ and on GPUs (NVIDIA GH200, V100, V100S) for $L\geq18$, the largest sizes ($L\geq25$) on GH200 only.
The autocorrelators
$C_j(t)=s_j\langle\psi(t)|\sigma^z_j|\psi(t)\rangle$ are recorded on a logarithmic time grid of 500 points per decade, from $t=10^{-2}$ to
$t_{\max}=10^4$ ($10^3$ for $L=30$); the cost of a run is set by $t_{\max}$, not by the number of output times. 
We use $L=8$--$30$, with $2000$ samples per disorder strength for $L\leq12$, down to $300$ for $L=22$; $L=23$--$25$ ($64$--$100$ samples) cover $W=4$--$6$, and $L=26$--$30$ ($50$ samples) only $W=5$ (Table~\ref{tab:samples}).

The traces agree with exact diagonalization to the storage precision, and with Krylov propagation to $10^{-12}$. The algorithm, its CPU and GPU
implementations, performance, accuracy checks and the full list of samples are given in the SM (Sec.~\ref{sec:numerics} and
Table~\ref{tab:samples}).
 
\section{Site-resolved relaxation times}
\label{sec:tau_extraction}
 
\paragraph{Long-time value and band.}
For each site we define the long-time (LT) value and its fluctuation as the mean and standard deviation of $C_j(t)$ over the last $10\%$ of the
simulation times, ${T}_{\rm LT}=[0.9\,t_{\max},t_{\max}]$, i.e., $[9\times10^3,10^4]$,
\begin{equation}
C_j^{\rm LT}=\big\langle C_j(t)\big\rangle_{T_{\rm LT}},\qquad
\sigma_j=\big\langle\big(C_j(t)-C_j^{\rm LT}\big)^2\big\rangle_{T_{\rm LT}}^{1/2},
\label{eq:Clong}
\end{equation}
where $\langle\cdot\rangle_{T_{\rm LT}}$ averages over the sampled times in $T_{\rm LT}$ (500 points per decade on a
logarithmic grid, see SM). The convergence band is defined by $\mathcal B_j=[C_j^{\rm LT}-2\sigma_j,\,C_j^{\rm LT}+2\sigma_j]$.
 
\begin{figure}[t!]
  \centering
  \includegraphics[width=.95\columnwidth]{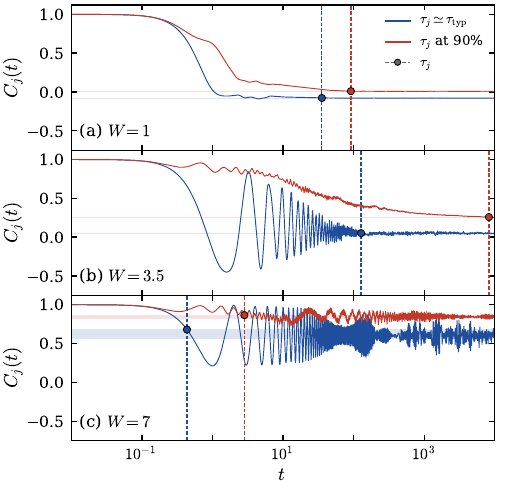}
  \caption{{\bf{Definition of the relaxation time $\tau_j$.}}
  (a)--(c) Autocorrelators $C_j(t)$ of two sites at $L=22$ for $W=1$, $3.5$ and $7$: a site with $\tau_j$ close to $\tau_{\rm typ}$ (blue) and
  a site at the 90th percentile of the $\tau_j$ distribution (red). Shaded bands: $C_j^{\rm LT}\pm2\sigma_j$ [Eq.~\eqref{eq:Clong}]; dots and
  dashed lines: $\tau_j$. At $W=7$ the typical site is a one-body resonance [Eq.~\eqref{eq:onebody}] and $\tau_j=0.43$ is close to a quarter of
  its precession period, $\pi/2\Omega_j=0.48$.}
  \label{fig:taudef}
\end{figure}

\paragraph{Definition of the relaxation times $\tau_j$.}
Let $\widetilde C_j(t)$ be the centred five-point moving average of $C_j(t)$ on the time grid. The relaxation time $\tau_j$ is the earliest
grid time $t_i$ such that $\widetilde C_j(t_{i+k})\in\mathcal B_j$ for $k=0,\dots,9$ [Fig.~\ref{fig:taudef}(a)--(c)]. Requiring ten
consecutive points suppresses isolated crossings due to oscillations. Two refinements are needed at strong disorder:
(i) for \emph{fast} sites, whose band already contains the initial value 
($2\sigma_j\geq\frac12|1-C_j^{\rm LT}|$), the entry criterion is
meaningless and $\tau_j$ is the first passage of the half-decade running mean of $C_j(t)$ through its late-time value (SM);
(ii) for the other sites, except one-body resonances (see below), the entry is confirmed by requiring the half-decade running mean to stay
within $C_j^{\rm LT}\pm\max(2\sigma_j,0.5|1-C_j^{\rm LT}|)$ up to $t_{\max}/10^{1/4}$; otherwise $\tau_j$ is moved to the end of the last
excursion out of the band.
 
\begin{figure}[t!]
  \includegraphics[width=\columnwidth]{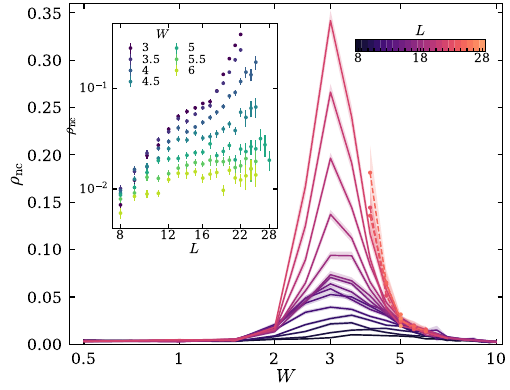}
  \caption{{\bf{Density of nonconverged sites $\rho_{\rm nc}$.}} Fraction of all sites of all samples that are not converged at $t_{\max}=10^4$, plotted versus $W$
  for $L=8$--$28$ (colors; dashed with dots for $L\geq23$); bands: standard errors over samples. Inset: $\rho_{\rm nc}$ versus $L$ (log-log) for
  $W=3$--$6$, with power-law fits $\rho_{\rm nc}\propto L^{p}$ on $14\leq L\leq22$.}
  \label{fig:em_nc}
\end{figure}

\paragraph{Nonconverged sites.}
Nonconverged sites can occur, in particular if $C_j(t)$ still drifts even at the largest simulation time. In order to capture such behaviors, we fit $C_j(t)=a_j+b_jt$ over the LT window $T_{\rm LT}$, and call a site ``nonconverged'' if the moving average 
$\widetilde C_j(t)$ never remains inside the band $\mathcal B_j$ for ten consecutive grid points before $t_{\max}$, or if the fitted
variation over the LT window exceeds the fluctuations, $|b_j|\,(0.1\,t_{\max})>2\sigma_j$. Nonconverged sites are excluded from $P(\tau_j)$, $\tau_{\rm typ}$ and
${\rm Var}(\ln\tau_j)$ (setting them to $t_{\max}$ instead changes none of the conclusions, see SM) and are retained in all analyses of
$C_j^{\rm LT}$. Their density $\rho_{\rm nc}$ (Fig.~\ref{fig:em_nc}) is below $1\%$ for $W\leq2$, peaks at $W\simeq3$ and grows with $L$ at fixed
$t_{\max}$ wherever $\tau_{\rm typ}$ does: $\rho_{\rm nc}\propto L^{p}$ with $p\simeq4$ at $W=3$, $2.5$ at $W=4$, $1$ at $W=4.5$ and
$p\simeq0$ for $W\geq5$ (inset), where $\rho_{\rm nc}\approx1$--$2\%$ independently of $L$. The size dependence of $\rho_{\rm nc}$ thus stops
at the same $W_c\sim 5-6$ as that of $\tau_{\rm typ}$. Other convergence rules are compared in the SM (Fig.~\ref{fig:sm_nc}).

\paragraph{Robustness of the relaxation time estimates.}
We have tested other definitions for $\tau_j$ (first passage of the running mean through $C_j^{\rm LT}$, bare band entry, see SM), which slightly change the magnitude of $\tau_{\rm typ}$, mostly in the ergodic regime, but not its dependence on $W$ and $L$. Most importantly, the critical disorder strength $W_c \approx  5.5$ where a strong qualitative change of $\tau_{\rm typ}(L,W)$ is observed, does not depend on the retained rule, see SM, Fig.~\ref{fig:sm_taurules}.

\section{Single-site dynamics}
\label{sec:onebody_em}

At strong disorder, a spin whose neighbours remain frozen in their initial orientations behaves as an isolated two-level system in the
effective longitudinal field $\epsilon_j=h_j+\Delta_{j-1}s_{j-1}+\Delta_j s_{j+1}$ and the transverse field $\Gamma$. It precesses around
the tilted field,
\be
C_j(t)=1-A_j\,(1-\cos\Omega_j t),
\label{eq:onebody}
\ee 
with $A_j=\frac{\Gamma^2}{\epsilon_j^2+\Gamma^2}$, and $\Omega_j=2\sqrt{\epsilon_j^2+\Gamma^2}$
with LT value $C_j^{\rm LT}=1-A_j$ and fluctuation $\sigma_j=A_j/\sqrt2$. Since $2\sigma_j=\sqrt{2}A_j >|1-C_j^{\rm LT}|$, such a site is a fast site:
$\tau_j$ is the first zero of the half-decade running mean of $A_j\cos\Omega_jt$, which lies at $\Omega_j\tau_j=\kappa=1.500$, slightly before
the quarter period $\pi/2$ (SM, Sec.~\ref{sec:rules}). Eliminating $\epsilon_j$ from $\tau_j=\kappa/\Omega_j$ and $C_j^{\rm LT}=1-A_j$ gives
$\tau_j=(\kappa/2\Gamma)\sqrt{1-C_j^{\rm LT}}$, i.e., the arch of Eq.~\eqref{eq:arch}. It connects strongly detuned spins
($|\epsilon_j|\gg\Gamma$), which keep the memory of their initial orientation, and reach $C_j^{\rm LT}\to1$ fast ($\tau_j\simeq\kappa/2|\epsilon_j|\sim1/W$),
to resonant spins ($|\epsilon_j|\lesssim\Gamma$), which lose it, $C_j^{\rm LT}\to0$, on the longest one-body time $\kappa/2\Gamma$.
 
\begin{figure}[h!]
  \centering
  \includegraphics[width=\columnwidth]{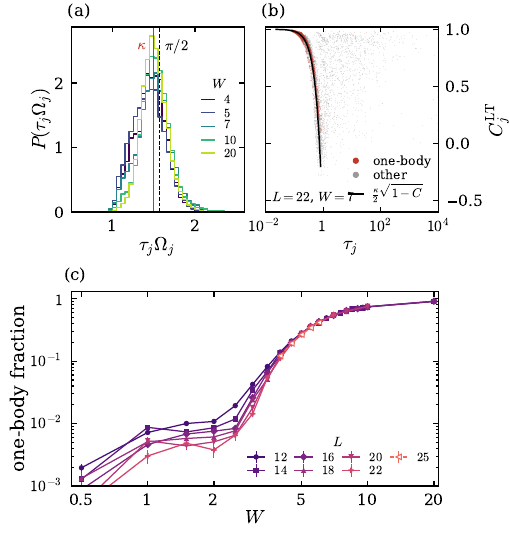}
\caption{{\bf Single-spin (one-body) dynamics.}
(a) Distribution of $\tau_j\Omega_j$ over spins with one-body dynamics,
at $L=16$ for $W=4$--$20$. Red line: median $\kappa=1.50$ ($W\geq5$);
dashed line: quarter period $\pi/2$.
(b) $\tau_j$ and $C_j^{\rm LT}$ of all converged spins at $L=22$, $W=7$:
spins with one-body dynamics (red) lie on the arch Eq.~\eqref{eq:arch},
while the others (grey) relax more slowly.
(c) Fraction of spins with one-body dynamics (identified as in SM,
Sec.~\ref{sec:onebody}) versus $W$ for $L=12$--$25$; error bars: bootstrap
over samples. Below $W\simeq3$ this fraction is of order $10^{-2}$ and
decreases with $L$; above, it rises steeply and becomes $L$-independent
for $W\gtrsim5$.}
  \label{fig:onebody}
\end{figure}

Figure~\ref{fig:onebody} tests this picture on the sites whose LT value agrees with the two-level prediction $1-A_j$, computed from the fields,
couplings and initial state (one-body dynamics, SM Sec.~\ref{sec:onebody}). Their $\tau_j\Omega_j$ is narrowly distributed around $\kappa$, with
median $1.50$ and interquartile range $1.37$--$1.62$, independently of $W$ [Fig.~\ref{fig:onebody}(a)], and they fall on the arch, while the other
sites relax more slowly [Fig.~\ref{fig:onebody}(b)]. A fit of Eq.~\eqref{eq:arch} to the one-body approximation of Fig.~\ref{fig:fig2}(a)--(c) with
$W\geq5$ gives $\kappa=1.485$, within $1\%$ of the predicted value (dotted lines in Fig.~\ref{fig:fig2}). The fraction of sites described by one-body dynamics is
of order $10^{-2}$ and decreases with $L$ for $W\lesssim3$, where single spins are absorbed by the ergodic dynamics; it then rises steeply and
becomes independent of $L$, $0.27$, $0.55$ and $0.91$ at $W=5$, $7$ and $20$ [Fig.~\ref{fig:onebody}(c)]. 
These fractions are lower bounds: nearly resonant spins with $|\epsilon_j|<\Gamma/2$ ($A_j\geq0.8$) flip almost completely, so that their $C_j^{\rm LT}\simeq0$ cannot be told apart from thermalization, and they are not counted as one-body in Fig.~\ref{fig:onebody} (see also SM, Sec.~\ref{sec:onebody}).
Finally, since
$\tau_j\simeq\kappa/2|\epsilon_j|$ with $\epsilon_j$ spread over a width $\simeq W$, single sites give $P(\tau_j)\propto\tau_j^{-2}$, but only for
$\kappa/2W\lesssim\tau_j\lesssim\kappa/2\Gamma$: they make the fast peak of $P(\tau_j)$ in Fig.~\ref{fig:fig2}(d), whereas the power-law tail
at $\tau_j\gg1$, with $z<2$, comes from the other sites (SM, Sec.~\ref{sec:zto2}).

\setcounter{section}{0}
\setcounter{secnumdepth}{3}
\setcounter{figure}{0}
\setcounter{table}{0}
\setcounter{equation}{0}
\renewcommand{\thesection}{S\arabic{section}}
\renewcommand{\thefigure}{S\arabic{figure}}
\renewcommand{\thetable}{S\arabic{table}}
\renewcommand{\theequation}{S\arabic{equation}}
 
\onecolumngrid
\newpage
 
\begin{center}
{\bfseries\large
Supplemental Material:
\papertitle
\par}
\vspace{0.5cm}
 
Ashirbad Padhan\,\orcidlink{0000-0002-5118-7982}\textsuperscript{1,2},
Thibault Scoquart\,\orcidlink{0000-0002-0449-6344}\textsuperscript{1},
Fabien Alet\,\orcidlink{0000-0003-0802-6128}\textsuperscript{1},
Michele Filippone\,\orcidlink{0000-0003-1102-8335}\textsuperscript{2,*},
and Nicolas Laflorencie\,\orcidlink{0000-0001-8634-1006}%
\textsuperscript{1,$\dagger$}
 
\vspace{0.25cm}
 
{\itshape
\textsuperscript{1}Univ. Toulouse, CNRS, Laboratoire de Physique
Th\'eorique, Toulouse, France
\par}
 
{\itshape
\textsuperscript{2}Univ. Grenoble Alpes, CEA, IRIG-MEM-L\_Sim,
Grenoble, France
\par}
 
\vspace{0.15cm}
 
\textsuperscript{*}%
\href{mailto:michele.filippone@cea.fr}{michele.filippone@cea.fr}
\qquad
\textsuperscript{$\dagger$}%
\href{mailto:nicolas.laflorencie@cnrs.fr}{nicolas.laflorencie@cnrs.fr}
\end{center}
 
\vspace{0.3cm}
 This Supplemental Material gives the numerical method and data set (Sec.~\ref{sec:numerics}), the rules defining the relaxation
times, the value of $\kappa$ and the robustness of the results (Sec.~\ref{sec:rules}), the density of nonconverged sites for several
convergence rules (Sec.~\ref{sec:nc}), and the exponential growth of the typical relaxation time (Sec.~\ref{sec:btyp}).
We then describe the automatic detection of spins with one-body dynamics (Sec.~\ref{sec:onebody}) and the
approach of $z$ to 2 at strong disorder (Sec.~\ref{sec:zto2}). Section~\ref{sec:ptau} presents the distributions of local relaxation
times, with a quantile width of the distribution that complements ${\rm Var}(\ln\tau_j)$ (Sec.~\ref{sec:widths}) and a discussion of
the ill-defined average relaxation time (Sec.~\ref{sec:tauavg}). We then show the distribution of long-time values (Sec.~\ref{sec:clt})
and an overview of the averaged imbalance and its decay exponents (Sec.~\ref{sec:cbar}), with a two-population model of its residual
decay (Sec.~\ref{sec:toy}). Finally, Sec.~\ref{sec:obc_pbc} discusses the influence of boundary conditions (open vs periodic).

\tableofcontents
\let\addcontentsline\origaddcontentsline
 
\section{Numerical method and data set}
\label{sec:numerics}
 
\subsection{Chebyshev time evolution}
Each sample is one disorder realization of the Imbrie Hamiltonian Eq.~\eqref{eq:Hamiltonian} with one random product initial state $|\psi_0\rangle$ in the $\sigma^z$ basis,
$\sigma^z_j|\psi_0\rangle=s_j|\psi_0\rangle$, and $C_j(t)=s_j\langle\psi(t)|\sigma^z_j|\psi(t)\rangle$ with $|\psi(t)\rangle=e^{-iHt}|\psi_0\rangle$.
The model has no conserved quantity that reduces the Hilbert space, so $|\psi(t)\rangle$ is a vector of $\mathcal D=2^L$ complex amplitudes
($\mathcal D\simeq1.1\times10^9$ at $L=30$). We propagate it with a Chebyshev expansion of the evolution operator~\cite{TalEzer1984,kosloff_time-dependent_1988,kosloff_propagation_1994,weisse_kernel_2006,Fehske2008Computational}.
With $H'=(H-b)/a$, where $a=(E_{\max}-E_{\min})/2$ and $b=(E_{\max}+E_{\min})/2$, the spectrum of $H'$ lies in $[-1,1]$ and

\begin{equation}
e^{-iH\delta t}|\psi\rangle=e^{-ib\,\delta t}\Big[J_0(a\,\delta t)\,|\psi\rangle+2\sum_{k\geq1}(-i)^kJ_k(a\,\delta t)\,T_k(H')|\psi\rangle\Big],
\label{eq:cheb}
\end{equation}
where $J_k$ are Bessel functions of the first kind and $T_k$ Chebyshev polynomials. The vectors $T_k(H')|\psi\rangle$ follow from the
three-term recurrence $T_{k+1}(H')|\psi\rangle=2H'\,T_k(H')|\psi\rangle-T_{k-1}(H')|\psi\rangle$, one product $H|v\rangle$ per term. The bounds
need no computation: $E_{\min,\max}$ are the smallest and largest diagonal (classical) energies minus and plus $L\Gamma$, since
$\|\Gamma\sum_j\sigma^x_j\|=L\Gamma$. The coefficients $J_k(z)$ are computed by Miller's backward recurrence and the series is cut after the last
term with $|J_k(a\,\delta t)|>10^{-16}$, i.e., after $K\simeq a\,\delta t$ terms; the truncation error, bounded by $2\sum_{k>K}|J_k|$, is known
before the step and is $10^{-14}$--$10^{-13}$ for a whole run. One expansion is used between consecutive output times, so the total number of
products, $\simeq a\,t_{\max}$ ($a\simeq4L$ at $W=5$; about $10^6$ products at $L=24$, $W=5$), is essentially independent of the number of
output times: the logarithmic grid of 500 times per decade from $t=10^{-2}$ to $10^4$ (3001 times) costs about $5\%$ more than a coarse grid.
The observables $\langle\sigma^z_j(t)\rangle$ are stored in single precision (resolution $6\times10^{-8}$).

\subsection{CPU and GPU implementations}
The product $H|v\rangle$ is computed without storing $H$: in the $\sigma^z$ basis the off-diagonal part of $H$ only flips single spins.
We have 
$(H v)_s=E_s v_s+\Gamma\sum_{j}v_{s\oplus2^{j}}$, where $\oplus$ is the bitwise XOR, and the diagonal energies $E_s$ are precomputed. The CPU code (Fortran, optional OpenMP) fuses this
product with the Chebyshev update and works on blocks of $2^{j_B}$ configurations, so that flips of the lowest $j_B$ bits stay in cache and
higher flips pair contiguous blocks; it needs $72$ bytes per configuration ($E_s$ and four complex vectors). The product is limited by memory
bandwidth rather than arithmetic, so that production for $L\leq22$ used many single-thread runs, one sample each.
The GPU code is a CUDA port with one thread per configuration, the flips summed in the same order as on the CPU, the same Bessel coefficients and
series cut computed on the host.

Sizes up to $L=24$ were run on CPUs, part of $L=18$--$24$ on GH200, V100 and V100S GPUs, and $L\geq25$ on GH200 only. With the present codes, one $L=28$ sample to $t_{\max}=10^4$ takes about $6$\,h on a GH200 ; $L=30$ would exceed the $24$\,h job limit, hence $t_{\max}=10^3$ for $L=30$.

\subsection{Comparison with exact diagonalization and with Krylov propagation}
We compared the same samples with full exact diagonalization (ED), $|\psi(t)\rangle=\sum_n e^{-iE_nt}\langle n|\psi_0\rangle|n\rangle$, and with
Krylov (Lanczos) propagation~\cite{park_light_1986,Krylov_dynamics,hochbruck_lubich_1997,sidje_expokit_1998}, using Krylov spaces of dimension $m=30$
with full re-orthogonalization and sub-steps $a\,\delta t\leq10$, all in double precision on the same machine ($W=5$, $t\leq10^3$, $L=8$--$14$).
Chebyshev and Krylov agree with ED to $10^{-14}$ at short times; the difference grows slowly with time, by accumulation of rounding errors, and
remains below $10^{-11}$ up to $t=10^3$ for $L=8$--$12$. Chebyshev and Krylov agree with each other to $2\times10^{-12}$ for all
$L\leq14$. Krylov needs $2.3$--$2.5$ times more products for the same accuracy, because of the sub-steps, and is $4$--$5.5$ times slower, the
re-orthogonalization adding to the cost; it also needs $m$ stored vectors instead of four. Full ED is the fastest method for $L\leq10$ but
scales as $\mathcal D^3$ and is limited to $L\lesssim16$.

\subsection{Data set}
The samples available for each $(L,W)$ are listed in Table~\ref{tab:samples}.
 
\input{tab_samples}
 
\section{Relaxation times: rules and robustness}
\label{sec:rules}
 
\subsection{Definitions}
\label{sec:taurules}
All the rules defined below use the stored trace $C_j(t)$ on the logarithmic grid (500 points per decade) and three derived quantities: the long-time value
$C_j^{\rm LT}$ and the fluctuation $\sigma_j$, mean and standard deviation of $C_j(t)$ over $[0.9\,t_{\max},t_{\max}]$ [End Matter, Eq.~\eqref{eq:Clong}];
the centred five-point average $\widetilde C_j(t)$; and the half-decade running mean $\overline{m}_j(t)$, the average of $C_j$ over the grid points in
$[t\,10^{-1/4},t\,10^{1/4}]$, which removes oscillations faster than about $1/t$ while following the slow evolution. 
The rules we used are the following:
\begin{itemize}
\item[(a)] \emph{Band entry.} $\tau_j$ is the earliest grid time from which $\widetilde C_j$ stays inside the band $C_j^{\rm LT}\pm2\sigma_j$ for ten
consecutive grid points. The site is nonconverged if there is no such time, or if a linear fit $a_j+b_jt$ of $C_j(t)$ over
$[0.9\,t_{\max},t_{\max}]$ reveals a drift, $|b_j|\,(0.1\,t_{\max})>2\sigma_j$.
\item[(b)] \emph{First passage.} $\tau_j$ is the first time at which $\overline m_j(t)$ crosses the time average of $C_j$ over the last decade,
$[0.1\,t_{\max},t_{\max}]$ (crossing interpolated linearly in $\ln t$), or comes within $1\%$ of $|1-C_j^{\rm LT}|$ of it; nonconverged if neither
happens before $t_{\max}$. Since the running mean starts at $C_j(0)=1$ and ends at the late value, this records the first arrival rather than the
final settling.
\item[(c)] \emph{Rule of the main text.} Rule (a), with two refinements. Fast sites, whose band contains the initial value, $2\sigma_j\geq\frac12 |1-C_j^{\rm LT}|$,
are treated with rule (b), since (a) would return the first grid point. For the other sites the entry time is confirmed: $\overline m_j(t)$ must stay
within $C_j^{\rm LT}\pm\max(2\sigma_j,0.5|1-C_j^{\rm LT}|)$ from $\tau_j$ up to $t_{\max}/10^{1/4}$, otherwise $\tau_j$ is moved to the end of the last
excursion of $\widetilde C_j$ (of at least ten grid points) out of the band. The confirmation is skipped on spins with one-body dynamics
($|1-C_j^{\rm LT}-A_j|\leq0.15A_j+0.01$, End Matter), for which a late return of the oscillation into the band would otherwise move $\tau_j$ from the
first to a later half-period. Nonconverged sites are those of rule (a).
\end{itemize}
Two further rules are used for comparison in Sec.~\ref{sec:nc}: (d) \emph{stay within tolerance}, $\tau_j$ is the time after which $\overline m_j$
remains within $\max(0.05|1-C_j^{\rm LT}|,0.02)$ of the late value of rule (b) up to $t_{\max}$ (nonconverged otherwise); and (e) $\tau_j=\max(\tau_j^{\rm band},\tau_j^{\rm run})$, where $\tau_j^{\rm band}$ is the band entry of rule (a) and $\tau_j^{\rm run}$ the time after which $\overline m_j$ stays in the band, both with the band widened to $\max(2\sigma_j,0.02|1-C_j^{\rm LT}|)$ (fast sites as in rule (c); nonconverged if there is no entry or if the drift slope exceeds five standard errors).
 
\subsection{Spins with one-body dynamics and the value of $\kappa$}
For a spin with one-body dynamics, $C_j(t)=1-A_j(1-\cos\Omega_jt)$ [Eq.~\eqref{eq:onebody}], so that $C_j^{\rm LT}=1-A_j$ and $\sigma_j=A_j/\sqrt2$. Then
$2\sigma_j=\sqrt2A_j>|1-C_j^{\rm LT}|=A_j$: every spin with one-body dynamics is a fast site, and $\tau_j$ is given by the first passage (b) of the running mean of
$C_j(t)-C_j^{\rm LT}=A_j\cos\Omega_jt$ through zero. With $x=\Omega_jt$, the running mean is the average of $\cos x'$ over the grid points in
$[x\,10^{-1/4},x\,10^{1/4}]$, uniformly spaced in $\ln x'$. Its first zero, computed on the grid, lies at $x=1.500$, slightly before the zero of the
cosine itself, $\pi/2=1.571$: the window is symmetric in $\ln x'$, hence extends further below $x$ than above it in linear time, where the cosine
is still positive. Therefore
\begin{equation}
\tau_j=\frac{\kappa}{\Omega_j},\qquad \kappa=1.500 ,
\end{equation}
independently of $A_j$, $W$ and $L$, and the arch of Eq.~\eqref{eq:arch} has no free parameter. The measured median of $\tau_j\Omega_j$ on one-body
sites, $1.496$ [Fig.~\ref{fig:onebody}(a)], agrees with this value; the spread around it (interquartile range $1.37$--$1.62$) reflects deviations
of the actual traces from the pure two-level form.
 
\subsection{Comparison of the rules}
\begin{figure}[t]
  \centering
  \includegraphics[width=0.55\textwidth]{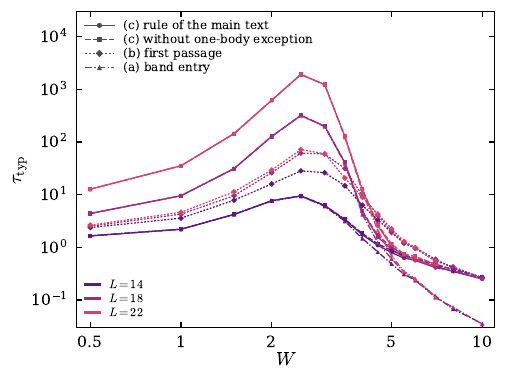}
  \caption{Typical relaxation time $\tau_{\rm typ}=\exp\langle\ln\tau_j\rangle$ versus $W$ for $L=14$, $18$ and $22$ (colors), for the rules defined in Sec.~\ref{sec:taurules}: (c) rule of the main text (solid), (c) without the one-body exception (dashed), (b) first passage of the half-decade running mean (dotted), and (a) bare entry into the band $C_j^{\rm LT}\pm2\sigma_j$ (dash-dotted). Nonconverged sites are excluded.}
  \label{fig:sm_taurules}
\end{figure}

Figure~\ref{fig:sm_taurules} compares $\tau_{\rm typ}$ obtained with rule (c), the same rule without the one-body exception, the first passage
(b), and the bare band entry (a). The rule of the End Matter and its variant without the one-body exception coincide
except at strong disorder, where the exception shortens $\tau_{\rm typ}$ by about $10\%$ ($0.92$ instead of $1.01$ at $L=18$, $W=5$). The bare
entry agrees with them for $W\lesssim4$ and falls below them at stronger disorder, because for fast sites the band already contains the initial
value $C_j(0)=1$. The first passage is much shorter in the ergodic regime, since it records the first crossing of $C_j^{\rm LT}$ rather than the
final settling (at $L=22$ its maximum is $\tau_{\rm typ}\simeq70$ instead of $2\times10^3$). All definitions nevertheless give the same
dependence on $W$ and $L$: a maximum at $W\simeq2.5$--$3$ that grows with $L$, and an $L$-independent decrease for $W\gtrsim5$.
 
\section{Nonconverged sites}
\label{sec:nc}

Site-resolved dynamics also allows for a quantitative counting
of the sites that have not converged by $t_{\max}$
(see EM, Fig.~\ref{fig:em_nc}).
Their density $\rho_{\rm nc}$ peaks at $W\sim 3$,
which roughly coincides with the maximum of $\tau_{\rm typ}$.

\begin{figure*}[t]
  \centering
  \includegraphics[width=\textwidth]{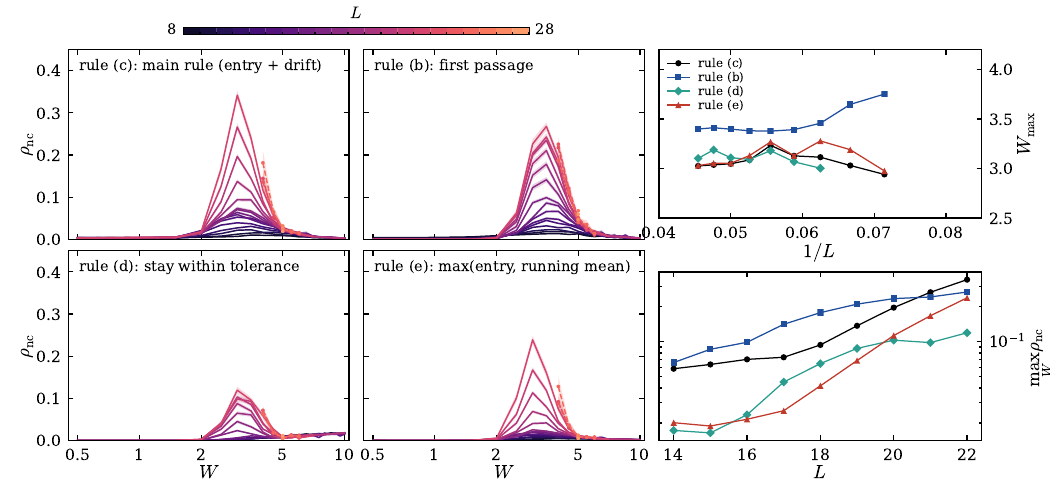}
\caption{Density of nonconverged sites $\rho_{\rm nc}$ (fraction of all sites of all samples not converged at $t_{\max}=10^4$) versus $W$ for all sizes $L=8$--$28$ (colors; dashed with dots for $L\geq23$). Left four panels: one convergence rule each, labelled by its code in Sec.~\ref{sec:rules}: rule (c) of the End Matter (band entry and drift test), (b) first passage of the half-decade running mean through $C_j^{\rm LT}$, (d) running mean staying within $\max(0.05|1-C_j^{\rm LT}|,0.02)$ of $C_j^{\rm LT}$ until $t_{\max}$, and (e) later of the band entry and a running-mean criterion with tolerance $0.02$, with a statistical drift test. Bands: standard errors over samples. Top right: position $W_{\max}$ of the maximum of $\rho_{\rm nc}$ (parabola in $\ln W$ through the three points around the maximum) versus $1/L$ for $14\leq L\leq22$. Bottom right: height of the maximum versus $L$.}
  \label{fig:sm_nc}
\end{figure*}

Figure~\ref{fig:sm_nc} shows the density $\rho_{\rm nc}$ of sites that have not converged by $t_{\max}=10^4$ for four rules of Sec.~\ref{sec:taurules}: (c), (b), (d) and (e).
Whatever the rule, $\rho_{\rm nc}$ is negligible for $W\leq2$ and for $W\gtrsim6$ ($\rho_{\rm nc}\leq2\%$ at $L=22$, $W=6$), and has a single maximum in between. The position of this maximum hardly depends on $L$: $W_{\max}\simeq3.0$--$3.3$ for rules (c), (d) and (e), and $3.4$ for the first passage (b) [Fig.~\ref{fig:sm_nc}, top right]. This is well below $W_c\simeq5.5$, where $\tau_{\rm typ}$ stops growing with $L$ (Sec.~\ref{sec:btyp}). The height of the maximum grows with $L$ for every rule [Fig.~\ref{fig:sm_nc}, bottom right; from $0.06$ to $0.34$ between $L=14$ and $22$ for rule (c)], and at $W=4$ the values for $L=23$--$25$ exceed those at $L=22$. At fixed $t_{\max}$, the nonconverged fraction measures the weight of the $\tau_j$ distribution beyond $t_{\max}$, which increases with $L$ wherever $\tau_{\rm typ}$ grows with $L$. The maximum of $\rho_{\rm nc}$ therefore marks the slowest dynamics in the accessible window rather than the transition itself.
 
\section{Exponential growth of the typical relaxation time}
\label{sec:btyp}
\begin{figure*}[t]
  \centering
  \includegraphics[width=\textwidth]{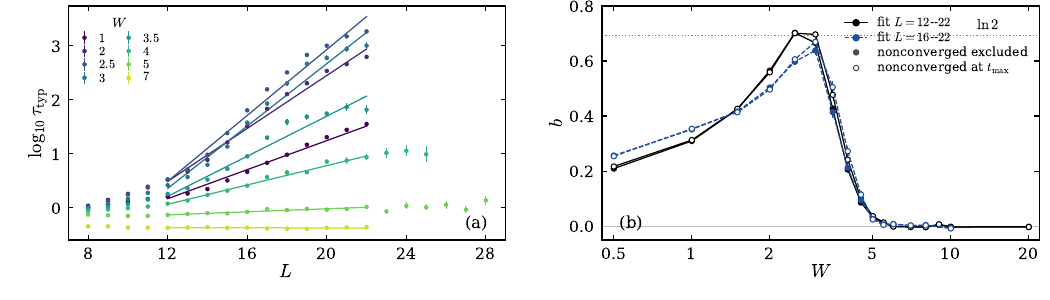}
  \caption{Exponential growth of the typical relaxation time. (a) $\log_{10}\tau_{\rm typ}$ versus $L$ for several $W$ (nonconverged sites
  excluded), with linear fits on $L=12$--$22$. (b) Growth rate $b$ of $\tau_{\rm typ}\propto e^{bL}$ versus $W$, from fits on $L=12$--$22$ (black,
  solid) and $L=16$--$22$ (blue, dashed), with nonconverged sites excluded (filled) or set to $t_{\max}$ (open). Dotted line: $\ln2$.}
  \label{fig:sm_btyp}
\end{figure*}

For each $W$ we fit $\ln\tau_{\rm typ}=\langle\ln\tau_j\rangle=a+bL$, weighted by the bootstrap errors, on $L=12$--$22$ and on $L=16$--$22$
(Fig.~\ref{fig:sm_btyp}). The growth rate $b$ increases from $0.21$ at $W=0.5$ to a maximum $b\simeq0.70$ at $W=2.5$--$3$, close to $\ln2$,
the growth rate of the Hilbert-space dimension, then drops sharply: $b=0.21$ at $W=4$, $0.09$ at $W=4.5$, $0.033\pm 0.033\pm0.003$ at $W=5$, $0.010\pm0.003$ at $W=5.5$, and zero within errors for $W\geq6$, i.e., $\tau_{\rm typ}$ no longer depends on $L$
.

On the ergodic side the growth reflects the finite-size plateau of $C_j(t)$: the smaller the plateau, the longer the slow (power-law) approach
to it lasts~\cite{scoquart_scaling_2025}. For $W\leq3$ the dependence on $L$ is not purely exponential ($\chi^2$ per degree of freedom $\gg1$,
and the two fit ranges differ by up to $0.1$ in $b$), and at $W=2.5$--$3$ the largest sizes approach $t_{\max}$.
Setting the nonconverged sites to $t_{\max}$ instead of excluding them increases $b$ only where $\rho_{\rm nc}$ is large ($b=0.24$ instead of
$0.21$ at $W=4$, $0.48$ instead of $0.43$ at $W=3.5$), and leaves the point where $b$ vanishes, $W\simeq5.5$--$6$, unchanged.
Note that deep in the ergodic side $\tau_{\rm typ}$ grows with $L$, even at $W=0.5$ ($b=0.21$), because the band $C_j^{\rm LT}\pm2\sigma_j$ shrinks with $L$ (temporal fluctuations decrease like $2^{-L/2}$), so the slow approach to the finite-size plateau takes longer.
 
\section{One-body dynamics and strong-disorder results}

\subsection{Automatic detection of one-body dynamics}
\label{sec:onebody}
The one-body (single-site) dynamics of Eq.~\eqref{eq:onebody} and its consequences for $\tau_j$ are discussed in the End Matter
(Fig.~\ref{fig:onebody}).
One-body resonant sites can be identified automatically, without fitting the time traces. For every site, we compute from the fields,
couplings and initial state, the frozen-neighbour field $\epsilon_j=h_j+\Delta_{j-1}s_{j-1}+\Delta_j s_{j+1}$ and the
corresponding two-level amplitude $A_j=\Gamma^2/(\epsilon_j^2+\Gamma^2)$. If spin $j$ behaves as an isolated two-level system,
Eq.~\eqref{eq:onebody} predicts its long-time value, $C_j^{\rm LT}=1-A_j$. We therefore compare this prediction with the measured long-time
value and flag the site as one-body resonant when they agree,
\begin{equation}
\big|\,(1-C_j^{\rm LT})-A_j\,\big|\leq0.15\,A_j+0.01 ,
\label{eq:ob1}
\end{equation}
{\it i.e.} when the memory lost by the site matches the one-body prediction within $15\%$ (plus a small absolute tolerance for tiny amplitudes).
For $A_j\to1$ ($|\epsilon_j|\ll\Gamma$) the prediction $C_j^{\rm LT}\simeq0$ coincides with the value of a thermalized site, so that the two cannot
be distinguished; when counting spins with one-body dynamics we therefore also require $A_j<0.8$, that is $|\epsilon_j|>\Gamma/2$. The test uses only quantities
that are available for every site, involves no adjustable parameter beyond the two tolerances, and is applied to all sites of all samples.

\subsection{$z\to2$ at strong disorder from resonance counting}
\label{sec:zto2}

For $P(\tau)\propto\tau^{-z}$, $\ln\tau$ is exponentially distributed with rate $z-1$, hence ${\rm Var}(\ln\tau)=(z-1)^{-2}$.
When using a finite window of time $\tau\in[\tau_{\rm min},\tau_{\rm max}]$ and defining
$\Lambda=\ln(\tau_{\max}/\tau_{\min})$, we have
\begin{equation}
{\rm Var}(\ln\tau)=\frac{1}{(z-1)^2}-\frac{\Lambda^2}{4\sinh^2[(z-1)\Lambda/2]},
\label{eq:varln}
\end{equation}
which is maximal, $\Lambda^2/12$, at $z=1$, and an even function of $z-1$.
These relations hold for a single power law, which does not fully account for the measured $P(\tau_j)$ (see below).
The value $z=2$ is generic for relaxation through isolated resonances: if a site relaxes on a time set by an energy mismatch,
$\tau\sim1/|\delta|$, and the density of mismatches is finite at $\delta=0$, then ${\rm Prob}(\tau>t)\propto1/t$, i.e., $P(\tau)\propto\tau^{-2}$.
Many-body resonances modify this counting~\cite{gopalakrishnan_low_2015,garratt_local_2021,garratt_resonant_2022,crowley_constructive_2022,long_phenomenology_2023,morningstar_avalanches_2022}.
In a localized chain with localization length $\zeta$, a resonance of range $r$ has a coupling $\sim e^{-r/\zeta}$, hence $\tau_r\sim e^{r/\zeta}$,
while the number of candidate resonances grows as $2^r=e^{r/\zeta_c}$ with $\zeta_c=1/\ln2$. The probability that a site relaxes on the
scale $\tau_r$ is therefore $\propto2^re^{-r/\zeta}$ per unit $r$, which gives $P(\ln\tau)\propto\tau^{\zeta/\zeta_c-1}$, i.e.,
\begin{equation}
z=2-\frac{\zeta}{\zeta_c}=2-\zeta\ln2 .
\label{eq:zzeta}
\end{equation}
This reduces to $z=2$ for $\zeta\to0$, and to $z=1$, where ${\rm Var}(\ln\tau_j)$ peaks, at the resonance-proliferation criterion $\zeta=\zeta_c$.

At strong disorder, a connected resonance between neighbouring spins requires both a transverse flip and the Ising coupling, with amplitude $\sim\Gamma\Delta/W^2$ per site, so that perturbatively $1/\zeta\simeq2\ln(W/W_0)$ and $2-z\simeq\ln2/[2\ln(W/W_0)]$: $z$ approaches 2 only logarithmically.

\paragraph{Estimating $z$ from the variance.}
At strong disorder $P(\tau_j)$ is the sum of two parts. The spins with one-body dynamics (End Matter) relax at $\tau_j=\kappa/2\sqrt{\epsilon_j^2+\Gamma^2}\leq\kappa/2\Gamma$;
since $|\epsilon_j|$ is nearly uniform on $[0,W]$, they form a fast peak with $P(\tau_j)\propto\tau_j^{-2}$ on $[\kappa/2W,\kappa/2\Gamma]$, i.e.,
${\rm Var}(\ln\tau_j)\to1$ as $W\to\infty$ (the dotted line of Fig.~\ref{fig:fig3}(b) is this one-body limit). The slow sites relax through
resonances that involve neighbouring spins, with couplings $\sim\Gamma^2/W$: their weight scales as $W^{-2}$ ($W^2$ times the fraction of sites
with $\tau_j>1$ is $7$--$12$ for $W=5$--$50$), and resonance counting gives $P(\tau_j)\propto\tau_j^{-2}$ only below these couplings, i.e., for
$\tau_j\gtrsim\tau_c=W/\Gamma^2$. In between, a shoulder of off-resonant processes is flatter: at $W=20$ ($50$), the local exponent of $P(\tau_j)$ is
$1.20$ ($1.15$) on $\tau_j\in[1,10]$ and $2.18\pm0.17$ ($2.11\pm0.32$) on $[10^2,10^4]$. The naive estimate $z=1+[{\rm Var}(\ln\tau_j)]^{-1/2}$
therefore mixes the two parts, and its approach to 2 at large $W$ reflects the one-body peak rather than the resonant tail.

We thus write $P(\tau_j)$ as a fast part, $\tau_j\leq\tau_c$, with weight $1-w$, mean $m_f$ and variance $\sigma_f^2$ of $\ln\tau_j$, all measured,
and a power-law tail $\tau_j^{-z}$ on $[\tau_c,t_{\max}]$, with $\lambda=z-1$ and $U=\ln(t_{\max}/\tau_c)$:
\begin{equation}
{\rm Var}(\ln\tau_j)=(1-w)\,\sigma_f^2+w\,\sigma_t^2+w(1-w)\,(\ln\tau_c+m_t-m_f)^2,
\label{eq:varmix}
\end{equation}
with $m_t=1/\lambda-U/(e^{\lambda U}-1)$ and $\sigma_t^2=1/\lambda^2-U^2e^{\lambda U}/(e^{\lambda U}-1)^2$ [Eq.~\eqref{eq:varln}]. The right-hand
side decreases monotonically with $\lambda$, so that Eq.~\eqref{eq:varmix} defines a unique $z_{\rm var}$ for each $(L,W)$, which we compute with
$\tau_c=W/\Gamma^2$ (nonconverged sites excluded; errors from a bootstrap over samples). These are the curves of the inset of
Fig.~\ref{fig:fig3}(b), extrapolated as $z_\infty+q/L$ on $L\geq12$ (stars; statistical and fit-window errors in quadrature). For $W\leq5$,
$z_{\rm var}(L)$ still decreases at the largest sizes and the extrapolation falls below one: these values signal the drift of $P(\tau_j)$ with $L$
rather than a measured $z<1$. At $W\leq3$ and $L\geq17$, ${\rm Var}(\ln\tau_j)$ exceeds the largest value allowed by Eq.~\eqref{eq:varmix}, and no
$z_{\rm var}$ exists.

\begin{figure}[t]
  \centering
  \includegraphics[width=0.55\textwidth]{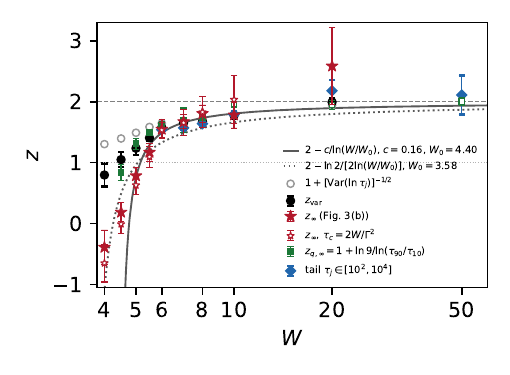}
  \caption{Approach of $z$ to 2 at strong disorder. Black: $z_{\rm var}$ from Eq.~\eqref{eq:varmix} with $\tau_c=W/\Gamma^2$; grey open: naive $1+[{\rm Var}(\ln\tau_j)]^{-1/2}$; both averaged over $L\geq15$, error bars: standard deviation over $L$. Filled red stars: extrapolated $z_\infty$ of the inset of Fig.~\ref{fig:fig3}(b); open red stars: same with $\tau_c=2W/\Gamma^2$. Green squares: exponent from the quantile width (Sec.~\ref{sec:widths}), $z_q=1+\ln9/\ln(\tau_{90}/\tau_{10})$, extrapolated to $L\to\infty$ (open: $W\geq10$, where the $10$--$90\%$ range lies within the one-body part). Blue: local exponent of $P(\tau_j)$ on $\tau_j\in[10^2,10^4]$ (pooled $L=12$--$16$). Lines: fits of the filled stars ($5\leq W\leq10$) to $2-c/\ln(W/W_0)$ (solid; $c=0.16$, $W_0=4.40$) and $2-\ln2/[2\ln(W/W_0)]$ (dotted; $W_0=3.58$) [Eq.~\eqref{eq:zzeta} with $1/\zeta\simeq2\ln(W/W_0)$]. Horizontal lines: dotted $z=1$, dashed $z=2$.}
  \label{fig:sm_zvar}
\end{figure}

Figure~\ref{fig:sm_zvar} shows $z_{\rm var}$ averaged over the sizes $L\geq15$ available at each $W$ (error bars: standard deviation over $L$). It grows from about $1.2$ at $W=5$ to $2$ at $W=20$. The naive estimate $1+[{\rm Var}(\ln\tau_j)]^{-1/2}$ is larger for $W\leq6$ and close to $z_{\rm var}$ beyond, and the local exponent of the far tail, $\tau_j\in[10^2,10^4]$, is consistent with $z=2$ at $W=20$--$50$. For $W\geq6$, $z_{\rm var}$ agrees with the extrapolated $z_\infty$ of Fig.~\ref{fig:fig3}(b) (filled stars), which barely changes when the cutoff is doubled, $\tau_c=2W/\Gamma^2$ (open stars).

We compare $z_\infty$ with the resonance form of Eq.~\eqref{eq:zzeta}, $2-z=c/\ln(W/W_0)$, where second-order hops give $c=\ln2/2$. On $5\leq W\leq10$, this form (dotted line, $W_0\simeq3.6$) describes the data and places $z=1$ at $W\simeq5.1$, close to $W_c$. With $c$ as a free parameter (solid line), the fit is better but gives a much smaller $c\simeq0.16$, so the strong-disorder regime is not yet reached for $W\leq10$.

\section{Distributions of local relaxation times $P(\tau_j)$}
\label{sec:ptau}
\subsection{Overview of the distributions}
\begin{figure*}[h!]
  \centering
  \includegraphics[width=.9\textwidth]{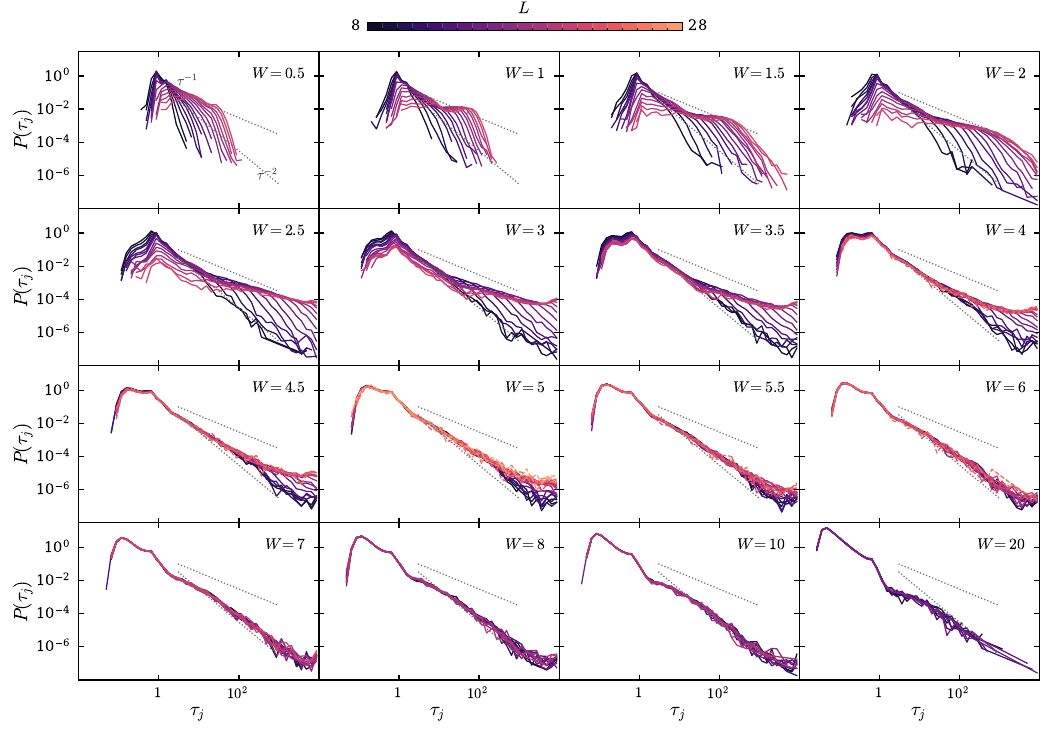}
  \caption{Distribution $P(\tau_j)$ of the relaxation times (rule (c) of Sec.~\ref{sec:rules}, nonconverged sites excluded; 8 bins per decade) for sixteen
  disorder strengths and all available sizes $L=8$--$28$ (colors; dashed for $L\geq23$). Dotted lines: $\tau^{-1}$ and $\tau^{-2}$.}
  \label{fig:sm_ptau}
\end{figure*}

Figure~\ref{fig:sm_ptau} shows $P(\tau_j)$ for sixteen disorder strengths and all sizes. For $W\leq1$ the distribution is peaked at $\tau_j\sim1$
with a tail that extends to larger $\tau_j$ as $L$ grows but has no power-law range. For $1.5\leq W\leq3.5$ a broad shoulder with a slope close
to $-1$ develops and moves to larger times with $L$, until it reaches $t_{\max}$; the distributions do not converge with $L$. From $W\gtrsim 5$ on,
all sizes start to collapse onto one curve: a fast peak at $\tau_j\lesssim1$ (spins with one-body dynamics) followed by a power-law tail $\tau_j^{-z}$ over three to four
decades, whose slope steepens with $W$ towards $-2$. The upturn at the largest $\tau_j$ for $W=4$--$5$ and large $L$ is the accumulation of
sites converging just before $t_{\max}$.
 
\subsection{Alternative to the variance of $\ln (\tau_j)$: quantile width of the distribution of relaxation times}
\label{sec:widths}
The variance ${\rm Var}(\ln\tau_j)$ used in Fig.~\ref{fig:fig3} requires a value of $\tau_j$ at every site. Nonconverged sites must therefore be either excluded, which biases the variance downward, or assigned $\tau_j=t_{\max}$, which only gives a lower bound on the true width; neither choice is fully satisfactory. A width that avoids this choice is the distance between two quantiles, $\ln(\tau_{90}/\tau_{10})$, where $\tau_{10}$ and $\tau_{90}$ are the values below which $10\%$ and $90\%$ of the $\tau_j$ lie, for all sites and samples at given $L$ and $W$. Nonconverged sites only need to be ranked above all converged ones, so this width is exact as long as fewer than $10\%$ of the sites are nonconverged; otherwise it is only a lower bound. For purely one-body dynamics, $P(\tau_j)\propto\tau_j^{-2}$, which gives $\ln(\tau_{90}/\tau_{10})=\ln9$ and ${\rm Var}(\ln\tau_j)=1$. More generally, a pure power law $P(\tau_j)\propto\tau_j^{-z}$ gives $\ln(\tau_{90}/\tau_{10})=\ln9/(z-1)$. Inverting this relation defines another estimate of the exponent, $z_q\equiv1+\ln9/\ln(\tau_{90}/\tau_{10})$. Extrapolated to $L\to\infty$, it agrees with $z_\infty$ obtained from the variance for $W\geq6$ (Fig.~\ref{fig:sm_zvar}).

\begin{figure}[t]
  \centering
  \includegraphics[width=0.6\textwidth]{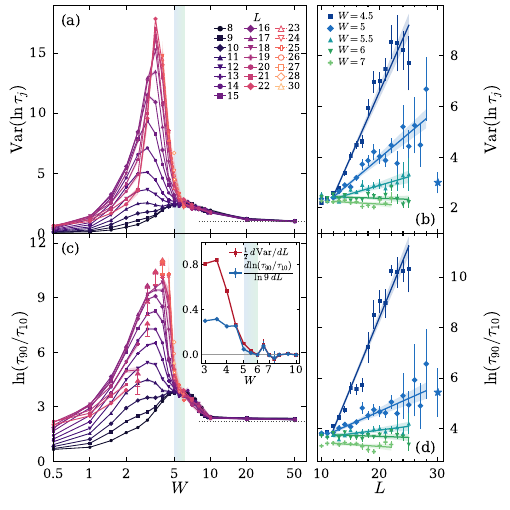}
  \caption{Width of the distribution of $\ln\tau_j$: variance (top) versus $10$--$90\%$ quantile range (bottom). (a) ${\rm Var}(\ln\tau_j)$ versus $W$ for $L=8$--$30$ (nonconverged sites excluded), as in Fig.~\ref{fig:fig3}(b). (b) ${\rm Var}(\ln\tau_j)$ versus $L$ for $W=4.5$--$7$, as in Fig.~\ref{fig:fig3}(d). (c) $\ln(\tau_{90}/\tau_{10})$ versus $W$, with nonconverged sites counted as $\tau_j>t_{\max}$; arrows: lower bounds, where more than $10\%$ of the sites are nonconverged. Inset: growth rates $d\ln\tau_{\rm typ}/dL$, $\frac12\,d{\rm Var}(\ln\tau_j)/dL$ and $d\ln(\tau_{90}/\tau_{10})/dL$ divided by $\ln9$, from linear fits on $L\geq12$. (d) $\ln(\tau_{90}/\tau_{10})$ versus $L$ for $W=4.5$--$7$. Lines in (b), (d): linear fits on $L\geq12$ ($2\sigma$ bands); stars: $L=30$ ($t_{\max}=10^3$). Dotted lines: one-body values ${\rm Var}=1$ and $\ln9$. Shaded band: transition region, as in Fig.~\ref{fig:fig3}. Error bars: bootstrap over samples.}
  \label{fig:sm_widths}
\end{figure}

Figure~\ref{fig:sm_widths} compares the two widths. They lead to the same conclusions. Both peak in the critical region (ergodic side) where they grow with $L$; both become independent of $L$ for $W\sim 5.5$, and reach the one-body value at large $W$. Below the peak, the $10\%$ of slowest sites include nonconverged ones at the largest sizes, so that only a lower bound is available there. On the localized side of the peak, the quantile width grows linearly with $L$, like the variance [Fig.~\ref{fig:sm_widths}(b,d)]. Its growth rate, divided by $\ln9$, equals $d\ln\tau_{\rm typ}/dL$ for a power law whose lower cutoff does not depend on $L$. It vanishes at the same disorder as the growth rates of $\ln\tau_{\rm typ}$ and of the variance [inset of Fig.~\ref{fig:sm_widths}(c)]. Close to the peak, the width grows faster than $\ln\tau_{\rm typ}$, as expected when a fixed one-body peak coexists with a tail that extends to longer times. Because it ignores the slowest $10\%$ of sites, the quantile width is less sensitive than the variance to rare samples with very long times. 

\subsection{Ill-defined average relaxation time}
\label{sec:tauavg}
\begin{figure*}[t]
  \centering
  \includegraphics[width=\textwidth]{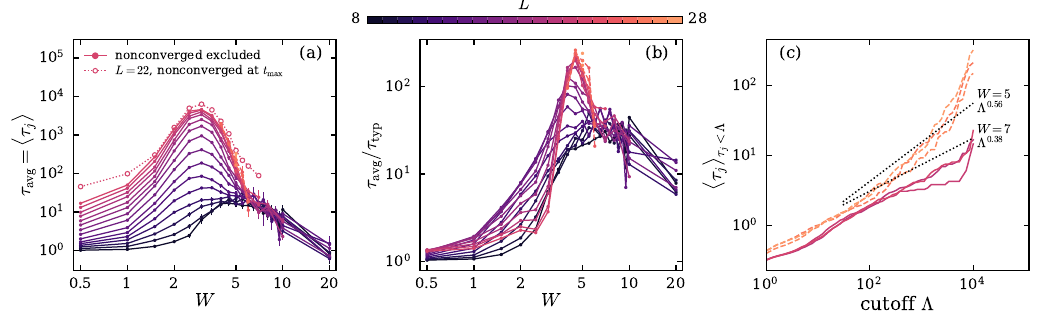}
  \caption{The average relaxation time is ill-defined. (a) $\tau_{\rm avg}=\langle\tau_j\rangle$ versus $W$ for all sizes (nonconverged sites
  excluded; open symbols: $L=22$ with nonconverged sites set to $t_{\max}$); error bars: standard errors over samples. (b) Ratio
  $\tau_{\rm avg}/\tau_{\rm typ}$. (c) Truncated mean $\langle\tau_j\rangle_{\tau_j<\Lambda}$ versus the cutoff $\Lambda$ at $W=5$ ($L=26$--$28$,
  dashed) and $W=7$ ($L=20$--$22$, solid); dotted: $\Lambda^{2-z}$ with $z=1.44$ and $1.62$ [Fig.~2(d)].}
  \label{fig:sm_tauavg}
\end{figure*}

For $1<z<2$ the mean of a power-law distribution diverges with its upper cutoff, $\langle\tau\rangle_{\tau<\tau_{\max}}\propto\tau_{\max}^{2-z}$, while the
typical value $\exp\langle\ln\tau\rangle$ stays finite. In a finite system the cutoff is set by the simulation time, so that the average
relaxation time $\tau_{\rm avg}=\langle\tau_j\rangle$ measures $t_{\max}$ rather than an intrinsic time scale. Figure~\ref{fig:sm_tauavg} shows
the consequences. (a) $\tau_{\rm avg}$ is dominated by the rarest slow sites: its error bars are large at $W\geq5$, it depends on whether
nonconverged sites are excluded or set to $t_{\max}$ (at $L=22$, $W=5$: $160$ versus $400$), and it grows with $L$ well beyond $W=5$, where
$\tau_{\rm typ}$ is independent of $L$. (b) The ratio $\tau_{\rm avg}/\tau_{\rm typ}$ is close to one only for $W\leq1$; it reaches $10^2$--$2.5\times10^2$
around $W=4.5$--$5$ and remains of order $20$--$50$ at $W=6$--$10$. (c) The mean of $\tau_j$ restricted to $\tau_j<\Lambda$ keeps growing with
$\Lambda$ up to $t_{\max}$, roughly as $\Lambda^{2-z}$ with the exponents of Fig.~2(d), and faster at the largest $\Lambda$ where the sites
accumulating near $t_{\max}$ contribute. The typical time, which converges, is therefore the appropriate measure.
 
\section{Distribution of the long-time values $P(C_{j}^{\rm LT})$}
\label{sec:clt}
\begin{figure*}[h!]
  \centering
  \includegraphics[width=\textwidth]{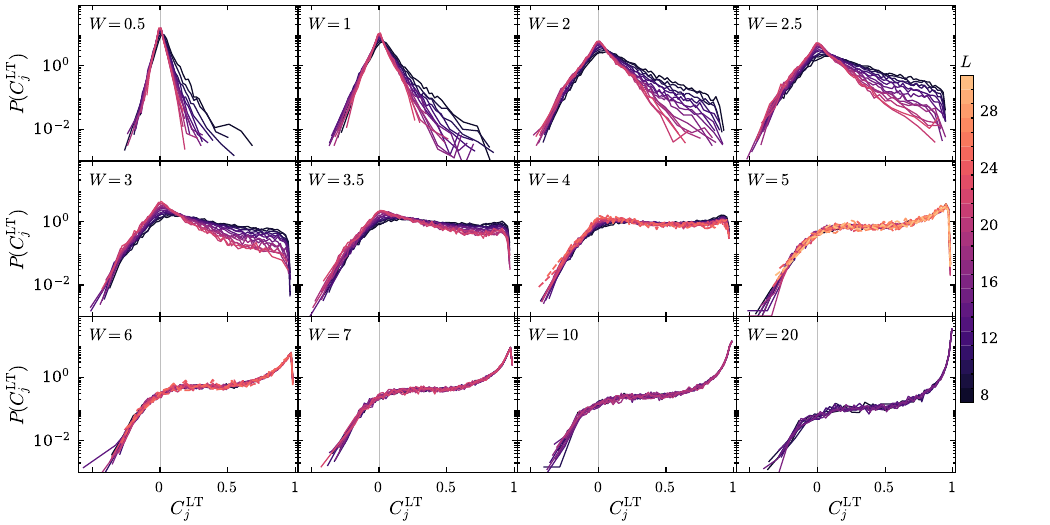}
\caption{Distribution of $C_j^{\rm LT}$ (all sites, including nonconverged ones) for twelve disorder strengths and all available sizes $L=8$--$30$ (colors; dashed for $L\geq23$). The sizes $L=23$--$25$ are available for $W=4$, $5$ and $6$, and $L=26$--$28$ and $L=30$ (with $t_{\max}=10^3$) only for $W=5$. Bins of width $0.02$, merged in the tails until each contains at least 25 sites (maximal width $0.1$).}
  \label{fig:sm_cltdist}
\end{figure*}

Figure~\ref{fig:sm_cltdist} shows the distribution of $C_j^{\rm LT}$ over all sites and samples. For $W\lesssim2.5$ it is peaked at
$C_j^{\rm LT}=0$; its positive tail, made of sites that retain memory of the initial state up to $t_{\max}$, shrinks with $L$, and the peak
narrows. Up to $W\approx 4$ the weight at $C_j^{\rm LT}>0$ continues to decrease with $L$.
For $W\gtrsim 5$ the distributions for all $L$ collapse: the distribution of the retained memory no longer depends on
system size, with a broad plateau and a peak near $C_j^{\rm LT}=1$ that sharpens with $W$. The fraction of negative values decreases from
$0.39$--$0.46$ at $W=1$ (growing with $L$) to $0.04$ at $W=5$ (independent of $L$).

\section{Averaged imbalance: overview and decay exponents}
\label{sec:cbar}
\subsection{Exact data}
\begin{figure*}[h!]
  \centering
  \includegraphics[width=\textwidth]{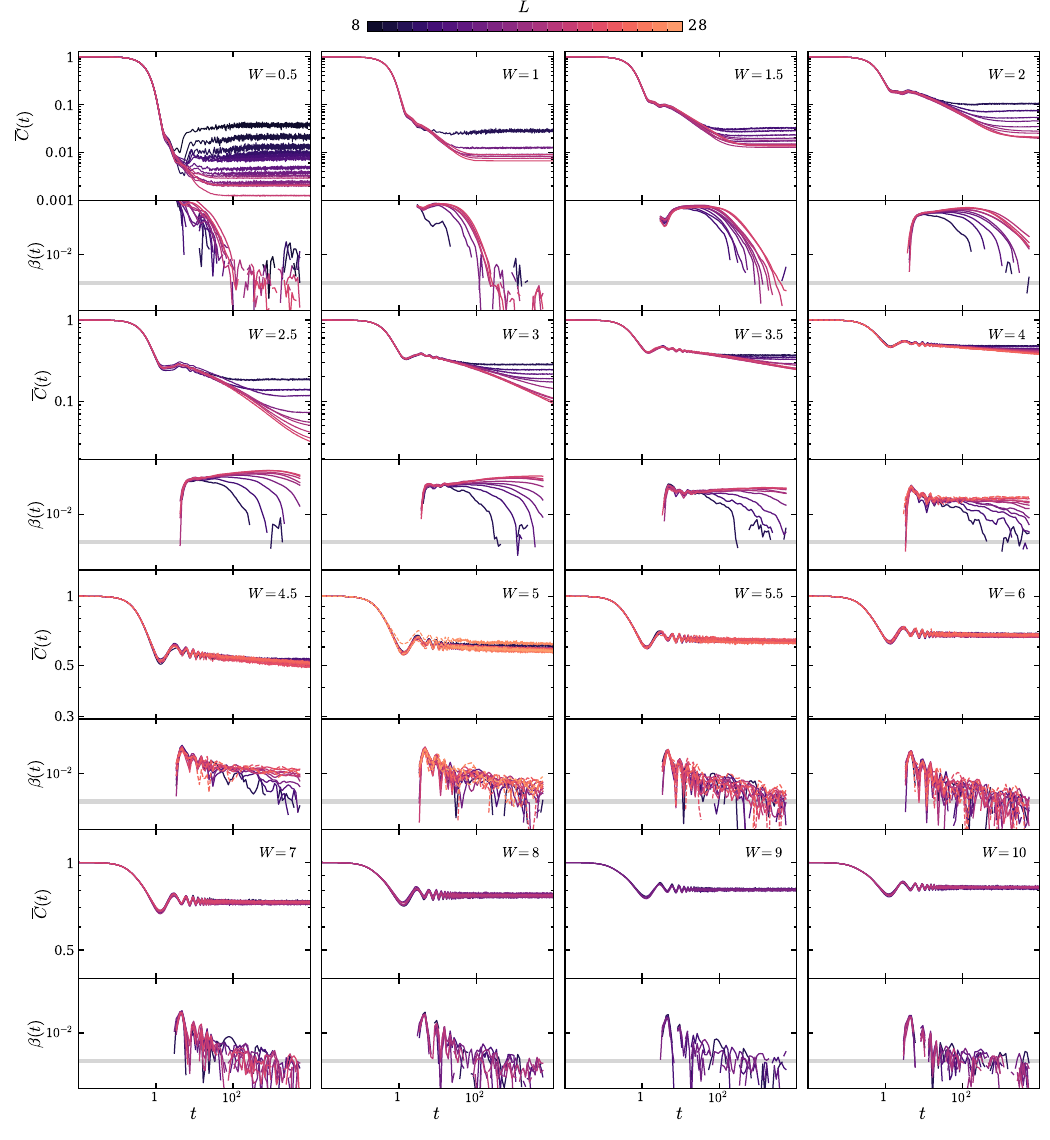}
 \caption{Averaged imbalance and its running decay exponent. For each of sixteen disorder strengths, upper panel: $C_{\rm avg}(t)$
  (sites and samples, $\leq300$ samples per point) for all available sizes (colors; dashed for $L\geq23$); lower panel: running exponent
  $\beta(t)=-d\ln C_{\rm avg}/d\ln t$, slope of a least-squares fit of $\ln C_{\rm avg}$ versus $\ln t$ over $[t/10^{1/4},t\,10^{1/4}]$ (positive values
  only). Grey line: resolution $\beta=10^{-3}$. Within a row, the $C_{\rm avg}$ panels share the same vertical axis.}
  \label{fig:sm_cbar}
\end{figure*}

Figure~\ref{fig:sm_cbar} shows in upper panels $C_{\rm avg}(t)$ for $W=0.5$--$10$ and all sizes for which per-sample traces are available.
For $W\leq2$, $C_{\rm avg}(t)$ appears to decay as a power law towards a finite-size plateau that decreases with $L$.
For $2.5\leq W\leq4.5$ the decay continues up to $t_{\max}$ for the largest sizes, while small systems saturate.
For $W\geq5$ the curves for all $L$ coincide and are almost flat after the initial oscillations.

The running exponent $\beta(t)=-d\ln C_{\rm avg}/d\ln t$ [lower panels of Fig.~\ref{fig:sm_cbar}] makes the difference between these regimes explicit. For $2.5\leq W\leq3.5$, $\beta(t)$ of the largest systems increases with time before turning down when $C_{\rm avg}$ reaches its finite-size plateau, at a time that grows with $L$. This increase reflects an effective logarithmic decay, $C_{\rm avg}(t)\simeq C_0-a\ln t$, for which $\beta(t)=a/C_{\rm avg}(t)$ grows as $C_{\rm avg}$ decreases. It follows from the broad distribution of convergence times in this regime: with $z\simeq1$, $P(\ln\tau_j)$ is nearly flat up to a cutoff that grows with $L$, so the number of sites still relaxing at time $t$ decreases linearly in $\ln t$. This logarithmic decay is transient: it ends when $t$ reaches the slowest $\tau_j$ of the system, at the finite-size plateau.

For $W=4$--$4.5$, $\beta(t)$ of the largest sizes is roughly constant ($0.01$--$0.04$), an apparent power law.
For $W\geq5$, $\beta(t)$ decreases steadily with time, for all $L$, down to the resolution $\simeq10^{-3}$: $C_{\rm avg}(t)$ approaches a plateau rather than decaying as a power law, and the small $\beta_{\rm eff}$ of Fig.~\ref{fig:fig4} (b) in this regime reflects the slow approach of a broad distribution of $C_j(t)$ to their non-zero long-time values.

\begin{figure*}[h!]
  \centering
  \includegraphics[width=\textwidth]{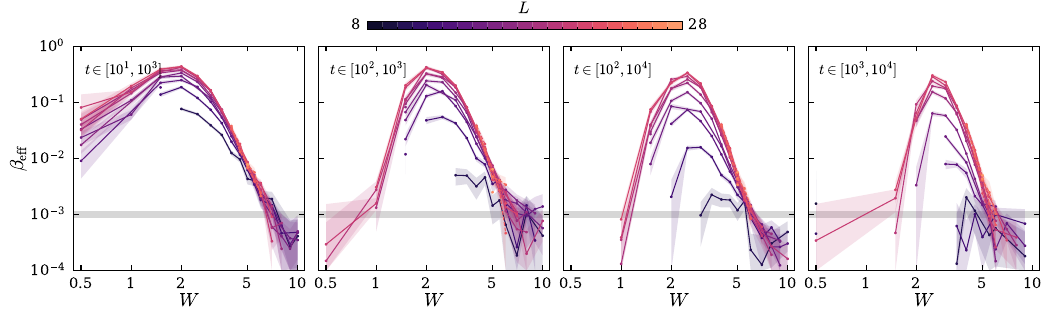}
  \caption{Effective exponent $\beta_{\rm eff}$ of $C_{\rm avg}(t)\propto t^{-\beta_{\rm eff}}$ fitted on four time windows, versus $W$ for all
  available sizes (colors; bands: bootstrap errors). Grey line: resolution $10^{-3}$. Panels for $[10^2,10^3]$ and $[10^3,10^4]$ correspond to
  Fig.~\ref{fig:fig4} (b).}
  \label{fig:sm_beta_win}
\end{figure*}

Figure~\ref{fig:sm_beta_win} gives $\beta_{\rm eff}$ for four time windows.
The earliest window, $[10,10^3]$, also captures the decay towards the finite-size plateau at weak disorder, where $\beta_{\rm eff}$ becomes small at late times only because of the plateau.
In all windows $\beta_{\rm eff}$ falls below the resolution at $W\simeq6$--$7$, independently of $L$.

\subsection{A two-population model for the residual decay of the averaged imbalance}
\label{sec:toy}
 
\paragraph{Motivation.}
Deep in the MBL regime the averaged imbalance $C_{\rm avg}(t)$ is almost flat, yet a fit to $t^{-\beta_{\rm eff}}$ still returns a small
positive exponent, which moreover decreases when the fit window is moved to later times, as seen in Fig.~\ref{fig:fig4} (b), Fig.~\ref{fig:sm_beta_win} and described in the previous paragraph. We show here that this
behaviour follows directly from the site-resolved picture of the main text: most sites have long reached their final value, and only a
minority of slow sites keep relaxing, with a broad distribution of relaxation times. We note that this type of two-population model with slow and fast individual degrees of freedom, and including the observation window, has also been  proposed or adopted in Refs.~\cite{Haldar_slow_PRB2025,long_phenomenology_2023,haldar2026}.

We split the sites according to their relaxation time $\tau_j$, with a threshold $\tau^*$ of order $10$.
\emph{Fast sites}, with $\tau_j\leq\tau^*$, are the vast majority. They include all spins with one-body dynamics
(Sec.~\ref{sec:onebody}) and the sites contributing to the intermediate-time
part of $P(\tau_j)$, between the fast one-body
peak and the slow power-law tail. They have reached their final value long before the fit windows ($t\geq10^2$) and only add a
constant to $C_{\rm avg}(t)$.
\emph{Slow sites}, with $\tau_j>\tau^*$, form the power-law tail $P(\tau_j)\propto\tau_j^{-z}$ of the main text and are only a few
percent of all sites. Each of them starts from $C_j(0)=1$ and relaxes to its own long-time value $C_j^{\rm LT}$, which can be anywhere
between $0$ (full relaxation) and $1$ (no relaxation). We call $1-C_j^{\rm LT}$ its \emph{relaxation amplitude} and describe its
dynamics by a single oscillation around this final value,
\begin{equation}
C_j(t)=C_j^{\rm LT}+\big(1-C_j^{\rm LT}\big)\cos\Omega_jt,
\label{eq:toy_site}
\end{equation}
with a frequency $\Omega_j$ that varies from site to site according to $P(\Omega)\propto\Omega^{z-2}$, independently of the amplitude.
Since $\tau\sim\kappa/\Omega$, this is the same tail, and the slow sites have frequencies below $\Omega_{\max}=\kappa/\tau^*$.
 
Averaging Eq.~\eqref{eq:toy_site} over all sites, the final values $C_j^{\rm LT}$ of all sites, fast and slow, add up to a constant,
while the oscillating terms of the slow sites add up to a decaying part whose size is set by their relaxation amplitudes:
\begin{equation}
C_{\rm avg}(t)=C_\infty+\rho_s\big[I(t)-I(t_{\max})\big].
\label{eq:toy_sm}
\end{equation}
The three ingredients are:
\begin{itemize}
\item $C_\infty$, the \emph{plateau}: the value of $C_{\rm avg}$ at the last simulated time $t_{\max}$. It contains the final values of
all sites, fast and slow.
\item $\rho_s$, the \emph{weight of the slow sites}: the sum of their relaxation amplitudes divided by the total number $N$ of sites,
\begin{equation}
\rho_s=\frac{1}{N}\sum_{j\,\in\,\text{slow}}\big(1-C_j^{\rm LT}\big).
\label{eq:rhos}
\end{equation}
It measures how much of the initial imbalance is still able to decay at late times.
\item $I(t)$, the \emph{relaxation function} of the slow sites: the average of $\cos\Omega t$ over the frequencies,
\begin{equation}
I(t)=\frac{\int_{\Omega_{\min}}^{\Omega_{\max}}d\Omega\,\Omega^{z-2}\cos\Omega t}{\int_{\Omega_{\min}}^{\Omega_{\max}}d\Omega\,\Omega^{z-2}},
\end{equation}
where $\Omega_{\max}=\kappa/\tau^*$ and $\Omega_{\min}$ are the frequencies of the fastest and slowest slow sites.
\end{itemize}
Subtracting $I(t_{\max})$ simply ensures that the model ends on the measured plateau.
 
\begin{figure}[t]
  \centering
  \includegraphics[width=\textwidth]{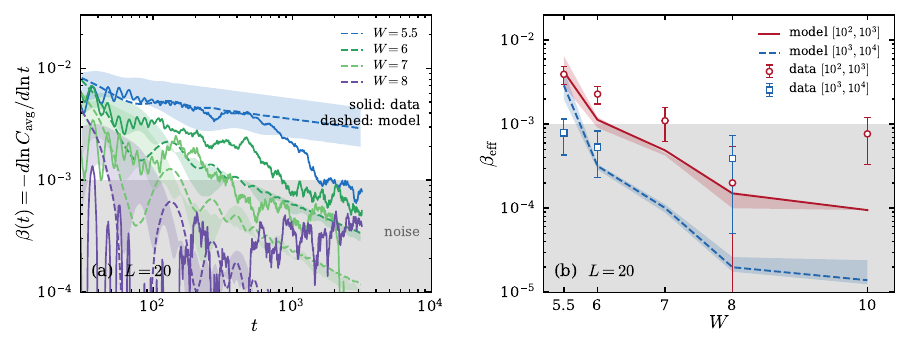}
  \caption{Two-population model of the residual decay of the averaged imbalance, Eq.~\eqref{eq:toy_sm}, at $L=20$, with slow sites
  $\tau_j>\tau^*$. (a) Running exponent $\beta(t)=-d\ln C_{\rm avg}/d\ln t$ (smoothed over $\pm0.5$ decade) for $W=5.5$, $6$, $7$ and $8$: data (solid)
  and model (dashed: $\tau^*=10$; bands: $3\leq\tau^*\leq30$). (b) $\beta_{\rm eff}$ from fits of the whole
  $C_{\rm avg}(t)$ to $t^{-\beta_{\rm eff}}$ on $[10^2,10^3]$ and $[10^3,10^4]$: data (symbols, bootstrap errors) and model (lines and
  bands as in (a)). Grey: noise level $\beta_{\rm eff}<10^{-3}$.}
  \label{fig:sm_toy}
\end{figure}

Between the two frequency cutoffs, the average of the cosines decays as a power law, $I(t)\propto t^{-(z-1)}$. The decaying part of the
signal therefore has the exponent $z-1$, which is of order one half. A fit of the \emph{whole} signal to $t^{-\beta_{\rm eff}}$, however,
measures its logarithmic slope,
\begin{equation}
\beta_{\rm eff}\simeq-\frac{d\ln C_{\rm avg}}{d\ln t}=(z-1)\,\frac{C_{\rm avg}(t)-C_\infty}{C_{\rm avg}(t)}.
\label{eq:betaeff_toy}
\end{equation}
This equation indicates that the effective decay exponent $\beta_{\rm eff}$ follows the exponent of the distribution $z-1$,  but renormalized by the fraction of the signal that is still decaying. In the MBL regime the plateau is large and
the decaying part is small, so this fraction is small and so is $\beta_{\rm eff}$. Moreover, the decaying part shrinks with time, so
$\beta_{\rm eff}$ decreases when the fit window is moved to later times. Only if the plateau were zero would $\beta_{\rm eff}$ give back
the tail exponent: the small $\beta_{\rm eff}$ of the MBL regime does not measure $z$.
 \begin{table}[!]
\centering
\caption{Inputs (top) and fitted exponent $\beta_{\rm eff}$ (bottom) of the two-population model at $L=20$, with $\tau^*=10$. Data
errors are bootstrap errors; ``$<1$'' means below the noise level.}
\label{tab:toy}
\begin{tabular}{lccccc}
\toprule
$W$ & 5.5 & 6 & 7 & 8 & 10\\
\midrule
fraction of slow sites ($\tau_j>\tau^*$) & 0.075 & 0.063 & 0.056 & 0.042 & 0.029\\
weight of slow sites $\rho_s$ & 0.027 & 0.019 & 0.016 & 0.012 & 0.007\\
tail exponent $z-1$ & 0.17 & 0.55 & 0.67 & 0.81 & 0.78\\
plateau $C_\infty$ & 0.63 & 0.67 & 0.73 & 0.77 & 0.82\\
\midrule
$\beta_{\rm eff}\times10^3$, $t\in[10^2,10^3]$, data & $3.9(9)$ & $2.3(5)$ & $1.1(5)$ & $<1$ & $<1$\\
\hphantom{$\beta_{\rm eff}\times10^3$, $t\in[10^2,10^3]$,} model & $4.2$ & $1.1$ & $0.49$ & $<1$ & $<1$\\
$\beta_{\rm eff}\times10^3$, $t\in[10^3,10^4]$, data & $0.8(4)$ & $0.5(3)$ & $<1$ & $<1$ & $<1$\\
\hphantom{$\beta_{\rm eff}\times10^3$, $t\in[10^3,10^4]$,} model & $2.9$ & $0.32$ & $0.10$ & $<1$ & $<1$\\
\bottomrule
\end{tabular}
\end{table}
All inputs are measured at $L=20$ (Table~\ref{tab:toy}): the slow sites and their values $C_j^{\rm LT}$, which give $\rho_s$; the
plateau $C_\infty$; and $z=z_\infty$ from the inset of Fig.~\ref{fig:fig3}(b). The only choice is the threshold $\tau^*$, which we set
to $10$, where the tail of $P(\tau_j)$ starts, and vary between $3$ and $30$ (bands in Fig.~\ref{fig:sm_toy}). The result depends only
weakly on it: a larger $\tau^*$ removes slow sites but also lowers $\Omega_{\max}$, and the two effects nearly compensate. The lower cutoff
$\Omega_{\min}$ is taken far below $1/t_{\max}$ and plays no role.
 
The slow sites carry only a small weight $\rho_s$, which decreases with $W$, and this is enough to account for the data
(Fig.~\ref{fig:sm_toy} and Table~\ref{tab:toy}). The running exponent decreases with time in the same way in the model and in the data
[panel (a)], and $\beta_{\rm eff}$ has the right order of magnitude in both fit windows from $W=5.5$ to $10$ [panel (b)]. The model also
reproduces the drop of $\beta_{\rm eff}$ from the earlier to the later window, which is why the disorder strength at which
$\beta_{\rm eff}$ reaches the noise level moves to smaller $W$ at later times. It tends to lie below the data at $W\geq6$, and above it
in the later window at $W=5.5$, close to the transition, where the tail exponent $z-1$ is small and the decay of the tail is slow.

From this analysis, we can conclude that the residual decay of the averaged imbalance is accounted for by a few percent of slow sites, each relaxing only partially, with a
size-independent power-law distribution of relaxation times, on top of a vast majority of sites that have already reached their
nonthermal final values. It is not a sign of slow thermalization.
 
\section{Influence of boundary conditions}
\label{sec:obc_pbc}

\begin{figure*}[t]
\centering
\includegraphics[width=\textwidth]{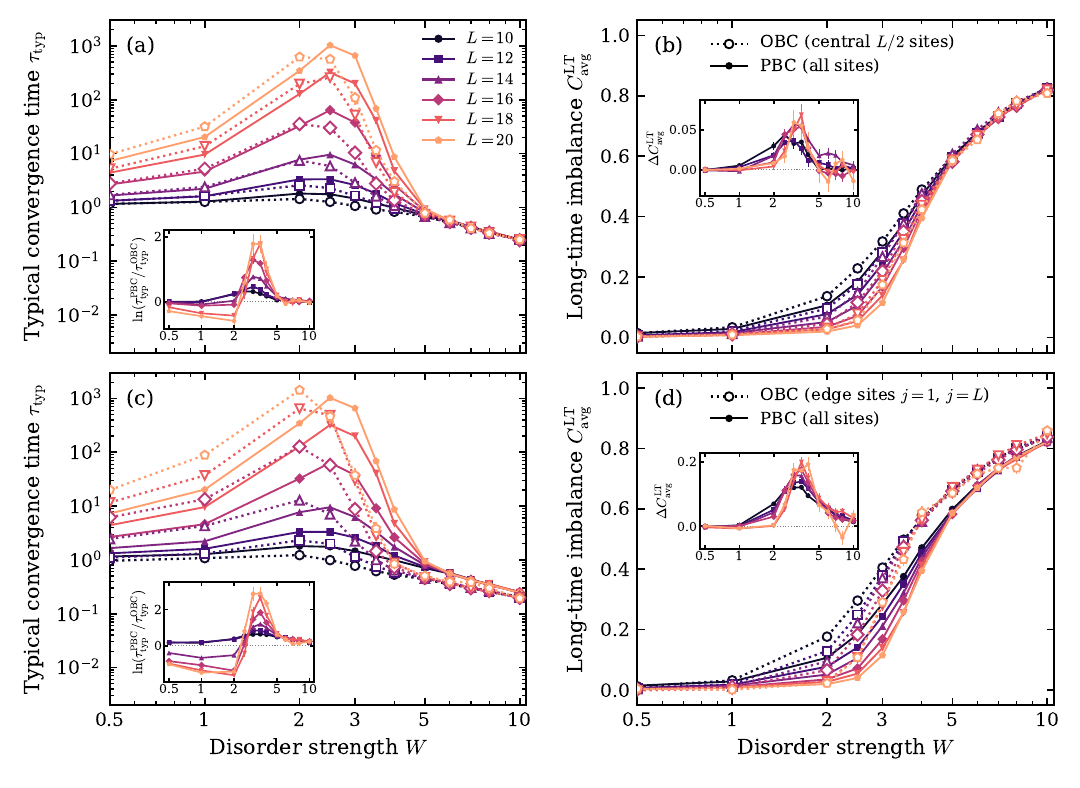}
\caption{Comparison of open (OBC, open symbols, dotted lines) and periodic (PBC, filled symbols, solid lines) boundary conditions for the Imbrie model for $L=10$--$20$. Left: typical convergence time $\tau_{\rm typ}=\exp\langle\ln\tau_j\rangle$ (nonconverged sites excluded). Right: long-time imbalance $C_{\rm avg}^{\rm LT}$, averaged over sites and samples. Top, (a) and (b): OBC central sites, the $L/2$ sites in the middle of the chain ($L/2+1$ when $L/2$ is odd). Bottom, (c) and (d): OBC end sites, $j=1$ and $j=L$. The PBC data (all sites, all equivalent) are the same in both rows. Insets: differences between the two boundary conditions at equal $L$, $\ln(\tau_{\rm typ}^{\rm PBC}/\tau_{\rm typ}^{\rm OBC})$ in (a) and (c), and $\Delta C_{\rm avg}^{\rm LT}=C_{\rm avg,OBC}^{\rm LT}-C_{\rm avg,PBC}^{\rm LT}$ in (b) and (d). Error bars: standard errors over samples. OBC samples per $W$: 1000, 800, 600, 400 and 300 for $L=10$, $12$, $14$, $16$ and $18$; for $L=20$, between $150$ and $250$.
\label{fig:sm_obc_pbc}}
\end{figure*}

We examine the influence of boundary conditions on the local relaxation dynamics by comparing open (OBC) and periodic (PBC) boundary conditions for the Imbrie model, for $L=10$--$20$, with the same time window and the same convergence rule. I an open chain  the two end spins are coupled to the rest of the chain only through a single bond. We therefore compare two groups of sites of the open chain with the periodic chain of the same length, for which all sites are equivalent: the $L/2$ central sites [Fig.~\ref{fig:sm_obc_pbc}(a,b)] and the two edge sites $j=1$ and $j=L$ [Fig.~\ref{fig:sm_obc_pbc}(c,d)]. For each group we show the typical relaxation time $\tau_{\rm typ}$ and the long-time value $C_{\rm avg}^{\rm LT}$ as functions of the disorder strength $W$.

Far from the transition, the central sites are insensitive to the boundary conditions. For $W\gtrsim6$, $\tau_{\rm typ}$ and $C_{\rm avg}^{\rm LT}$ coincide with the periodic values within error bars, and $\tau_{\rm typ}$ of the open chain also stops growing with $L$ around $W\simeq5-6$ [Fig.~\ref{fig:sm_obc_pbc}(a)]. At weak disorder, all sites lose the memory of their initial state with both boundary conditions [Fig.~\ref{fig:sm_obc_pbc}(b)]. Near the transition, on the ergodic side $2.5\lesssim W\lesssim4$, the open chain behaves like a somewhat shorter periodic chain, even far from its ends: $\tau_{\rm typ}$ still grows strongly with $L$, but more slowly than with PBC, and the central spins keep slightly more memory of their initial state. The end spins differ more strongly [Fig.~\ref{fig:sm_obc_pbc}(c,d)]. Near the transition they relax much faster than the periodic sites and keep a clearly larger memory, and both differences grow with $L$. In the ergodic regime, on the contrary, they relax more slowly, while in the localized regime they relax slightly faster and keep a slightly larger memory.

These boundary effects are consistent with the local nature of the relaxation processes in the Imbrie model. Unlike the random-field XXZ chain, the transverse field breaks the conservation of total magnetization, so that slow relaxation is not governed by spin-diffusion. Changing from PBC to OBC removes only the bond between sites $L$ and $1$, leaving the local Hamiltonian in the bulk unchanged. An end spin, with a single neighbour, has fewer partners to resonate with: it keeps more memory near the transition, and it is reached more slowly by the relaxation of the rest of the chain on the ergodic side. In the localized regime, where the dynamics is dominated by quasi-local processes, the influence of the boundary decreases rapidly away from the ends. The boundary effects are thus confined to the ends of the chain and to the vicinity of the transition, and the hierarchy of local relaxation times and the onset of size-independent dynamics are not sensitive to the choice of boundary conditions.

\end{document}

%% file: tab_samples.tex
\begin{table}[t]
\caption{Data set: disorder strengths $W$ (units of $\Gamma$),
samples per $W$ (one disorder realization and one random
product state each; all $L$ sites used), and maximal time
$t_{\max}$.}
\label{tab:samples}
\begin{ruledtabular}
\begin{tabular}{rlrr}
$L$ & $W$ & samples & $t_{\max}$ \\
\hline
8--11 & 0.5--10, 20, 50 & 2000\footnote{$L=$ 8--11: 1000 at $W=$ 20, 50.} & $10^{4}$ \\
12 & 0.5--10, 20, 50 & 2000\footnote{1000--1525 at $W=$ 2.5--9.5\,(step 1), 20, 50.} & $10^{4}$ \\
13 & 0.5--8, 9, 10, 20, 50 & 1000\footnote{100 at $W=$ 6.5; 99 at $W=$ 7.5.} & $10^{4}$ \\
14 & 0.5--10, 20, 50 & 1000\footnote{100 at $W=$ 6.5, 7.5, 8.5, 9.5.} & $10^{4}$ \\
15 & 0.5--10, 20, 50 & 1000\footnote{20 at $W=$ 6.5, 7.5, 8.5, 9.5.} & $10^{4}$ \\
16 & 0.5--10, 20, 50 & 1000\footnote{21 at $W=$ 6.5, 7.5, 8.5; 20 at $W=$ 9.5.} & $10^{4}$ \\
17--20 & 0.5--6, 7, 8, 10 & 500 & $10^{4}$ \\
21 & 0.5--6, 7 & 500\footnote{333--370 at $W=$ 1, 2, 2.5--6, 7.} & $10^{4}$ \\
22 & 0.5--6, 7 & 300 & $10^{4}$ \\
23--24 & 4--6 & 100 & $10^{4}$ \\
25 & 4--6 & 64 & $10^{4}$ \\
26--28 & 5 & 50 & $10^{4}$ \\
30 & 5 & 50 & $10^{3}$ \\
\end{tabular}
\end{ruledtabular}
\end{table}

%% file: imbrie.bib
@misc{SM,
note={See Supplemental Material for numerical details, robustness of the
convergence times, nonconverged sites, size scaling of $\tau_{\rm typ}$,
strong-disorder analysis, long-time values, and a toy model for the
imbalance decay.}
}

@article{herbrych2022,
  author  = {Herbrych, J. and Mierzejewski, M. and Prelov\v{s}ek, P.},
  title   = {Relaxation at different length scales in models of many-body localization},
  journal = {Phys. Rev. B},
  volume  = {105},
  pages   = {L081105},
  year    = {2022},
  doi     = {10.1103/PhysRevB.105.L081105}
}

@article{Imbrie_PRL,
  title = {Diagonalization and Many-Body Localization for a Disordered Quantum Spin Chain},
  author = {Imbrie, John Z.},
  journal = {Phys. Rev. Lett.},
  volume = {117},
  issue = {2},
  pages = {027201},
  numpages = {5},
  year = {2016},
  month = {Jul},
  publisher = {American Physical Society},
  doi = {10.1103/PhysRevLett.117.027201},
  url = {https://link.aps.org/doi/10.1103/PhysRevLett.117.027201}
}

@article{Tarzia2020,
  author        = {Tarzia, Marco},
  title         = {Many-Body Localization Transition in Hilbert Space},
  journal       = {Physical Review B},
  volume        = {102},
  pages         = {014208},
  year          = {2020},
  doi           = {10.1103/PhysRevB.102.014208},
}

@article{ABANIN2021168415,
title = {Distinguishing localization from chaos: Challenges in finite-size systems},
journal = {Annals of Physics},
volume = {427},
pages = {168415},
year = {2021},
issn = {0003-4916},
doi = {https://doi.org/10.1016/j.aop.2021.168415},
url = {https://www.sciencedirect.com/science/article/pii/S000349162100021X},
author = {D.A. Abanin and J.H. Bardarson and G. {De Tomasi} and S. Gopalakrishnan and V. Khemani and S.A. Parameswaran and F. Pollmann and A.C. Potter and M. Serbyn and R. Vasseur}
}

@article{haldar2026,
  title = {Beyond the imbalance: Site-resolved dynamics probing resonances in many-body localization},
  author = {Haldar, Asmi and Scoquart, Thibault and Alet, Fabien and Laflorencie, Nicolas},
  journal = {Phys. Rev. B},
  volume = {114},
  issue = {2},
  pages = {024208},
  numpages = {19},
  year = {2026},
  month = {Jul},
  publisher = {American Physical Society},
  doi = {10.1103/q3r8-6vyt},
  url = {https://link.aps.org/doi/10.1103/q3r8-6vyt}
}

@article{padhan_long-range_2026,
  title = {Long-Range Resonances in Quasiperiodic Many-Body Localization},
  author = {Padhan, Ashirbad and Colbois, Jeanne and Alet, Fabien and Laflorencie, Nicolas},
  journal = {Phys. Rev. Lett.},
  volume = {136},
  issue = {19},
  pages = {197101},
  numpages = {10},
  year = {2026},
  month = {May},
  publisher = {American Physical Society},
  doi = {10.1103/h9mp-t4qz},
  url = {https://link.aps.org/doi/10.1103/h9mp-t4qz}
}

@article{biroli2024large-deviation,
  title = {Large-deviation analysis of rare resonances for the many-body localization transition},
  author = {Biroli, Giulio and Hartmann, Alexander K. and Tarzia, Marco},
  journal = {Phys. Rev. B},
  volume = {110},
  issue = {1},
  pages = {014205},
  numpages = {33},
  year = {2024},
  month = {Jul},
  publisher = {American Physical Society},
  doi = {10.1103/PhysRevB.110.014205},
  url = {https://link.aps.org/doi/10.1103/PhysRevB.110.014205}
}

@article{PhysRevB.104.024202,
  title = {Rare thermal bubbles at the many-body localization transition from the Fock space point of view},
  author = {De Tomasi, Giuseppe and Khaymovich, Ivan M. and Pollmann, Frank and Warzel, Simone},
  journal = {Phys. Rev. B},
  volume = {104},
  issue = {2},
  pages = {024202},
  numpages = {13},
  year = {2021},
  month = {Jul},
  publisher = {American Physical Society},
  doi = {10.1103/PhysRevB.104.024202},
  url = {https://link.aps.org/doi/10.1103/PhysRevB.104.024202}
}

@article{Krylov_dynamics,
  title = {New Approach to Many-State Quantum Dynamics: The Recursive-Residue-Generation Method},
  author = {Nauts, Andr\'e and Wyatt, Robert E.},
  journal = {Phys. Rev. Lett.},
  volume = {51},
  issue = {25},
  pages = {2238--2241},
  numpages = {0},
  year = {1983},
  month = {Dec},
  publisher = {American Physical Society},
  doi = {10.1103/PhysRevLett.51.2238},
  url = {https://link.aps.org/doi/10.1103/PhysRevLett.51.2238}
}

@article{nandy_dephasing_2021,
  title = {Dephasing in strongly disordered interacting quantum wires},
  author = {Nandy, Sourav and Evers, Ferdinand and Bera, Soumya},
  journal = {Phys. Rev. B},
  volume = {103},
  issue = {8},
  pages = {085105},
  numpages = {11},
  year = {2021},
  month = {Feb},
  publisher = {American Physical Society},
  doi = {10.1103/PhysRevB.103.085105},
  url = {https://link.aps.org/doi/10.1103/PhysRevB.103.085105}
}

@article{laflorencie_cat_2025,
  title = {Cat states carrying long-range correlations in the many-body localized phase},
  author = {Laflorencie, Nicolas and Colbois, Jeanne and Alet, Fabien},
  journal = {Phys. Rev. B},
  volume = {112},
  issue = {22},
  pages = {224207},
  numpages = {25},
  year = {2025},
  month = {Dec},
  doi = {10.1103/gtfr-nblw},
  url = {https://link.aps.org/doi/10.1103/gtfr-nblw}
}

@article{serbyn_quantum_2014,
  title = {Quantum quenches in the many-body localized phase},
  author = {Serbyn, Maksym and Papi\ifmmode \acute{c}\else \'{c}\fi{}, Z. and Abanin, D. A.},
  journal = {Phys. Rev. B},
  volume = {90},
  issue = {17},
  pages = {174302},
  numpages = {10},
  year = {2014},
  month = {Nov},
  publisher = {American Physical Society},
  doi = {10.1103/PhysRevB.90.174302},
  url = {https://link.aps.org/doi/10.1103/PhysRevB.90.174302}
}

@article{colbois_statistics_2024,
  title = {Statistics of systemwide correlations in the random-field {XXZ} chain: Importance of rare events in the many-body localized phase},
  author = {Colbois, Jeanne and Alet, Fabien and Laflorencie, Nicolas},
  journal = {Phys. Rev. B},
  volume = {110},
  issue = {21},
  pages = {214210},
  numpages = {25},
  year = {2024},
  month = {Dec},
  doi = {10.1103/PhysRevB.110.214210},
  url = {https://link.aps.org/doi/10.1103/PhysRevB.110.214210}
}

@article{serbyn_local_2013,
	title = {Local {Conservation} {Laws} and the {Structure} of the {Many}-{Body} {Localized} {States}},
	volume = {111},
	url = {http://link.aps.org/doi/10.1103/PhysRevLett.111.127201},
	doi = {10.1103/PhysRevLett.111.127201},
	number = {12},
	urldate = {2014-10-10},
	journal = {Phys. Rev. Lett.},
	author = {Serbyn, Maksym and Papić, Z. and Abanin, Dmitry A.},
	month = sep,
	year = {2013},
	pages = {127201},
}

@article{huse_phenomenology_2014,
	title = {Phenomenology of fully many-body-localized systems},
	volume = {90},
	url = {http://link.aps.org/doi/10.1103/PhysRevB.90.174202},
	doi = {10.1103/PhysRevB.90.174202},
	number = {17},
	urldate = {2015-07-24},
	journal = {Phys. Rev. B},
	author = {Huse, David A. and Nandkishore, Rahul and Oganesyan, Vadim},
	month = nov,
	year = {2014},
	pages = {174202},
}

@article{gornyi_interacting_2005,
  author =        {Gornyi, I. V. and Mirlin, A. D. and Polyakov, D. G.},
  journal =       {Phys. Rev. Lett.},
  month =         nov,
  number =        {20},
  pages =         {206603},
  title =         {{Interacting} {Electrons} in {Disordered} {Wires}:
                   {Anderson} {Localization} and {Low}-{T}
                   {Transport}},
  volume =        {95},
  year =          {2005},
  doi =           {10.1103/PhysRevLett.95.206603},
  url =           {http://link.aps.org/doi/10.1103/PhysRevLett.95.206603},
}

@article{basko_metalinsulator_2006,
  author =        {Basko, D. M. and Aleiner, I. L. and Altshuler, B. L.},
  journal =       {Annals of Physics},
  month =         may,
  number =        {5},
  pages =         {1126--1205},
  title =         {Metal-insulator transition in a weakly interacting
                   many-electron system with localized single-particle
                   states},
  volume =        {321},
  year =          {2006},
  doi =           {10.1016/j.aop.2005.11.014},
  issn =          {0003-4916},
  url =           {http://www.sciencedirect.com/science/article/pii/S0003491605002630},
}

@article{oganesyan_localization_2007,
  author =        {Oganesyan, Vadim and Huse, David A.},
  journal =       {Phys. Rev. B},
  month =         apr,
  number =        {15},
  pages =         {155111},
  title =         {Localization of interacting fermions at high
                   temperature},
  volume =        {75},
  year =          {2007},
  doi =           {10.1103/PhysRevB.75.155111},
  url =           {http://link.aps.org/doi/10.1103/PhysRevB.75.155111},
}

@book{abrahams_50_2010,
	title = {50 {Years} of {Anderson} {Localization}},
	volume = {24},
	url = {https://www.worldscientific.com/worldscibooks/10.1142/7663},
	urldate = {2019-09-16},
	publisher = {World Scientific},
	editor = {Abrahams, E.},
	year = {2010}
}

@article{anderson_absence_1958,
	title = {Absence of {Diffusion} in {Certain} {Random} {Lattices}},
	volume = {109},
	url = {http://link.aps.org/doi/10.1103/PhysRev.109.1492},
	doi = {10.1103/PhysRev.109.1492},
	number = {5},
	urldate = {2014-07-22},
	journal = {Phys.  Rev.},
	author = {Anderson, P. W.},
	month = mar,
	year = {1958},
	pages = {1492--1505}
}

@article{RevModPhys.91.021001,
  title = {Colloquium: Many-body localization, thermalization, and entanglement},
  author = {Abanin, Dmitry A. and Altman, Ehud and Bloch, Immanuel and Serbyn, Maksym},
  journal = {Rev. Mod. Phys.},
  volume = {91},
  issue = {2},
  pages = {021001},
  numpages = {26},
  year = {2019},
  month = {May},
  publisher = {American Physical Society},
  doi = {10.1103/RevModPhys.91.021001},
  url = {https://link.aps.org/doi/10.1103/RevModPhys.91.021001}
}

@article{sierant_many-body_2025,
  title = {Many-Body Localization in the Age of Classical Computing},
  author = {Sierant, Piotr and Lewenstein, Maciej and Scardicchio, Antonello and Vidmar, Lev and Zakrzewski, Jakub},
  year = {2025},
  month = jan,
  journal = {Reports on Progress in Physics},
  volume = {88},
  number = {2},
  pages = {026502},
  publisher = {IOP Publishing},
  issn = {0034-4885},
  doi = {10.1088/1361-6633/ad9756},
  urldate = {2025-04-14}
}

@article{doggen_many-body_2018,
  author =        {Doggen, Elmer V. H. and Schindler, Frank and
                   Tikhonov, Konstantin S. and Mirlin, Alexander D. and
                   Neupert, Titus and Polyakov, Dmitry G. and
                   Gornyi, Igor V.},
  journal =       {Phys. Rev. B},
  month =         nov,
  number =        {17},
  pages =         {174202},
  title =         {Many-body localization and delocalization in large
                   quantum chains},
  volume =        {98},
  year =          {2018},
  doi =           {10.1103/PhysRevB.98.174202},
  url =           {https://link.aps.org/doi/10.1103/PhysRevB.98.174202},
}

@article{luitz_ergodic_2017,
author = {Luitz, David J. and Bar Lev, Yevgeny},
title = {The ergodic side of the many-body localization transition},
journal = {Annalen der Physik},
volume = {529},
number = {7},
pages = {1600350},
doi = {https://doi.org/10.1002/andp.201600350},
year = {2017}
}

@article{weiner_slow_2019,
  author =        {Weiner, Felix and Evers, Ferdinand and Bera, Soumya},
  journal =       {Phys. Rev. B},
  month =         {Sep},
  pages =         {104204},
  title =         {Slow dynamics and strong finite-size effects in
                   many-body localization with random and quasiperiodic
                   potentials},
  volume =        {100},
  year =          {2019},
  doi =           {10.1103/PhysRevB.100.104204},
  url =           {https://link.aps.org/doi/10.1103/PhysRevB.100.104204},
}

@article{scoquart_scaling_2025,
  title = {Scaling of many-body localization transitions: Quantum dynamics in Fock space and real space},
  author = {Scoquart, Thibault and Gornyi, Igor V. and Mirlin, Alexander D.},
  journal = {Phys. Rev. B},
  volume = {112},
  issue = {6},
  pages = {064203},
  numpages = {32},
  year = {2025},
  month = {Aug},
  doi = {10.1103/qcvd-n2yk},
  url = {https://link.aps.org/doi/10.1103/qcvd-n2yk}
}

@article{scoquart_role_2024,
  title = {Role of Fock-space correlations in many-body localization},
  author = {Scoquart, Thibault and Gornyi, Igor V. and Mirlin, Alexander D.},
  journal = {Phys. Rev. B},
  volume = {109},
  issue = {21},
  pages = {214203},
  numpages = {26},
  year = {2024},
  month = {Jun},
  publisher = {American Physical Society},
  doi = {10.1103/PhysRevB.109.214203},
  url = {https://link.aps.org/doi/10.1103/PhysRevB.109.214203}
}

@article{panda_can_2020,
  author =        {Panda, R. K. and Scardicchio, A. and Schulz, M. and
                   Taylor, S. R. and Žnidarič, M.},
  journal =       {EPL},
  pages =         {67003},
  title =         {Can we study the many-body localisation transition
                   {?}},
  volume =        {128},
  year =          {2020},
  doi =           {10.1209/0295-5075/128/67003},
}

@article{chanda_time_2020,
  author =        {Chanda, Titas and Sierant, Piotr and
                   Zakrzewski, Jakub},
  journal =       {Phys. Rev. B},
  month =         jan,
  number =        {3},
  pages =         {035148},
  title =         {Time dynamics with matrix product states: {Many}-body
                   localization transition of large systems revisited},
  volume =        {101},
  year =          {2020},
  doi =           {10.1103/PhysRevB.101.035148},
  url =           {https://link.aps.org/doi/10.1103/PhysRevB.101.035148},
}

@article{sierant_thouless_2020,
  author =        {Sierant, Piotr and Delande, Dominique and
                   Zakrzewski, Jakub},
  journal =       {Phys. Rev. Lett.},
  month =         may,
  number =        {18},
  pages =         {186601},
  title =         {Thouless {Time} {Analysis} of {Anderson} and
                   {Many}-{Body} {Localization} {Transitions}},
  volume =        {124},
  year =          {2020},
  doi =           {10.1103/PhysRevLett.124.186601},
  url =           {https://link.aps.org/doi/10.1103/PhysRevLett.124.186601},
}

@article{sierant_challenges_2022,
  author =        {Sierant, Piotr and Zakrzewski, Jakub},
  journal =       {Phys. Rev. B},
  month =         jun,
  number =        {22},
  pages =         {224203},
  title =         {Challenges to observation of many-body localization},
  volume =        {105},
  year =          {2022},
  doi =           {10.1103/PhysRevB.105.224203},
  url =           {https://link.aps.org/doi/10.1103/PhysRevB.105.224203},
}

@article{morningstar_avalanches_2022,
  author =        {Morningstar, Alan and Colmenarez, Luis and
                   Khemani, Vedika and Luitz, David J. and
                   Huse, David A.},
  journal =       {Phys. Rev. B},
  month =         may,
  number =        {17},
  pages =         {174205},
  title =         {Avalanches and many-body resonances in many-body
                   localized systems},
  volume =        {105},
  year =          {2022},
  doi =           {10.1103/PhysRevB.105.174205},
  url =           {https://link.aps.org/doi/10.1103/PhysRevB.105.174205},
}

@article{serbyn_interferometric_2014,
  author  = {Serbyn, Maksym and Knap, Michael and Gopalakrishnan, Sarang and Papi\'c, Zlatko and Yao, Norman Y. and Laumann, Chris R. and Abanin, Dmitry A. and Lukin, Mikhail D. and Demler, Eugene A.},
  title   = {Interferometric Probes of Many-Body Localization},
  journal = {Phys. Rev. Lett.}, volume = {113}, pages = {147204}, year = {2014},
  doi     = {10.1103/PhysRevLett.113.147204}
}

@article{serbyn_loschmidt_2017,
  author  = {Serbyn, Maksym and Abanin, Dmitry A.},
  title   = {Loschmidt echo in many-body localized phases},
  journal = {Phys. Rev. B}, volume = {96}, pages = {014202}, year = {2017},
  doi     = {10.1103/PhysRevB.96.014202}
}

@article{serbyn_universal_2013,
	title = {Universal {Slow} {Growth} of {Entanglement} in {Interacting} {Strongly} {Disordered} {Systems}},
	volume = {110},
	url = {https://link.aps.org/doi/10.1103/PhysRevLett.110.260601},
	doi = {10.1103/PhysRevLett.110.260601},
	number = {26},
	urldate = {2019-09-16},
	journal = {Phys. Rev. Lett.},
	author = {Serbyn, Maksym and Papi{\'c}, Z. and Abanin, Dmitry A.},
	month = jun,
	year = {2013},
	pages = {260601}
}

@article{znidaric_many-body_2008,
  author =        {\v{Z}nidari\v{c}, Marko and Prosen, Toma\v{z} and
                   Prelov\v{s}ek, Peter},
  journal =       {Phys. Rev. B},
  month =         feb,
  number =        {6},
  pages =         {064426},
  title =         {Many-body localization in the {Heisenberg} {XXZ}
                   magnet in a random field},
  volume =        {77},
  year =          {2008},
  doi =           {10.1103/PhysRevB.77.064426},
  url =           {http://link.aps.org/doi/10.1103/PhysRevB.77.064426},
}

@article{pal_many-body_2010,
  author =        {Pal, Arijeet and Huse, David A.},
  journal =       {Phys. Rev. B},
  month =         nov,
  number =        {17},
  pages =         {174411},
  title =         {Many-body localization phase transition},
  volume =        {82},
  year =          {2010},
  doi =           {10.1103/PhysRevB.82.174411},
  url =           {https://link.aps.org/doi/10.1103/PhysRevB.82.174411},
}

@article{bardarson_unbounded_2012,
  author =        {Bardarson, Jens H. and Pollmann, Frank and
                   Moore, Joel E.},
  journal =       {Phys. Rev. Lett.},
  month =         jul,
  number =        {1},
  pages =         {017202},
  title =         {Unbounded {Growth} of {Entanglement} in {Models} of
                   {Many}-{Body} {Localization}},
  volume =        {109},
  year =          {2012},
  doi =           {10.1103/PhysRevLett.109.017202},
  url =           {http://link.aps.org/doi/10.1103/PhysRevLett.109.017202},
}

@article{luitz_many-body_2015,
  author =        {Luitz, David J. and Laflorencie, Nicolas and
                   Alet, Fabien},
  journal =       {Phys. Rev. B},
  month =         feb,
  number =        {8},
  pages =         {081103(R)},
  title =         {Many-body localization edge in the random-field
                   {Heisenberg} chain},
  volume =        {91},
  year =          {2015},
  doi =           {10.1103/PhysRevB.91.081103},
  url =           {http://link.aps.org/doi/10.1103/PhysRevB.91.081103},
}

@article{bar_lev_absence_2015,
  author =        {Bar Lev, Yevgeny and Cohen, Guy and
                   Reichman, David R.},
  journal =       {Phys. Rev. Lett.},
  month =         mar,
  number =        {10},
  pages =         {100601},
  title =         {Absence of {Diffusion} in an {Interacting} {System}
                   of {Spinless} {Fermions} on a {One}-{Dimensional}
                   {Disordered} {Lattice}},
  volume =        {114},
  year =          {2015},
  doi =           {10.1103/PhysRevLett.114.100601},
  url =           {http://link.aps.org/doi/10.1103/PhysRevLett.114.100601},
}

@article{suntajs_quantum_2020,
  author =        {\v{S}untajs, Jan and Bon\v{c}a, Janez and Prosen, Toma\v{z} and
                   Vidmar, Lev},
  journal =       {Phys. Rev. E},
  month =         dec,
  number =        {6},
  pages =         {062144},
  title =         {Quantum chaos challenges many-body localization},
  volume =        {102},
  year =          {2020},
  doi =           {10.1103/PhysRevE.102.062144},
  url =           {https://link.aps.org/doi/10.1103/PhysRevE.102.062144},
}

@article{Suntajs_ergodicity_2020,
  title = {Ergodicity breaking transition in finite disordered spin chains},
  author = {\ifmmode \check{S}\else \v{S}\fi{}untajs, Jan and Bon\ifmmode \check{c}\else \v{c}\fi{}a, Janez and Prosen, Toma\ifmmode \check{z}\else \v{z}\fi{} and Vidmar, Lev},
  journal = {Phys. Rev. B},
  volume = {102},
  issue = {6},
  pages = {064207},
  numpages = {11},
  year = {2020},
  month = {Aug},
  publisher = {American Physical Society},
  doi = {10.1103/PhysRevB.102.064207},
  url = {https://link.aps.org/doi/10.1103/PhysRevB.102.064207}
}

@article{sels_dynamical_2021,
  author =        {Sels, Dries and Polkovnikov, Anatoli},
  journal =       {Phys. Rev. E},
  month =         nov,
  number =        {5},
  pages =         {054105},
  title =         {Dynamical obstruction to localization in a disordered
                   spin chain},
  volume =        {104},
  year =          {2021},
  doi =           {10.1103/PhysRevE.104.054105},
  url =           {https://link.aps.org/doi/10.1103/PhysRevE.104.054105},
}

@article{kiefer_slow_2021,
  title = {Slow delocalization of particles in many-body localized phases},
  author = {Kiefer-Emmanouilidis, Maximilian and Unanyan, Razmik and Fleischhauer, Michael and Sirker, Jesko},
  journal = {Phys. Rev. B},
  volume = {103},
  issue = {2},
  pages = {024203},
  numpages = {9},
  year = {2021},
  month = {Jan},
  publisher = {American Physical Society},
  doi = {10.1103/PhysRevB.103.024203},
  url = {https://link.aps.org/doi/10.1103/PhysRevB.103.024203}
}

@article{weisse_operator_2025,
  title = {Operator growth in disordered spin chains: Indications for the absence of many-body localization},
  author = {Weisse, A. and Gerstner, R. and Sirker, J.},
  journal = {Phys. Rev. Res.},
  volume = {7},
  issue = {3},
  pages = {033018},
  numpages = {27},
  year = {2025},
  month = {Jul},
  publisher = {American Physical Society},
  doi = {10.1103/wgss-nt8t},
  url = {https://link.aps.org/doi/10.1103/wgss-nt8t}
}

@article{deroeck_absence_2024,
      title={Absence of Normal Heat Conduction in Strongly Disordered Interacting Quantum Chains}, 
      author={Wojciech De Roeck and Lydia Giacomin and Francois Huveneers and Oskar Prosniak},
      journal={arXiv:2408.04338},
      year={2024},
      url={https://doi.org/10.48550/arXiv.2408.04338}
}

@article{schreiber_observation_2015,
  author =        {Schreiber, Michael and Hodgman, Sean S. and
                   Bordia, Pranjal and Lüschen, Henrik P. and
                   Fischer, Mark H. and Vosk, Ronen and Altman, Ehud and
                   Schneider, Ulrich and Bloch, Immanuel},
  journal =       {Science},
  month =         aug,
  number =        {6250},
  pages =         {842--845},
  title =         {Observation of many-body localization of interacting
                   fermions in a quasirandom optical lattice},
  volume =        {349},
  year =          {2015},
  doi =           {10.1126/science.aaa7432},
  issn =          {0036-8075, 1095-9203},
  url =           {http://www.sciencemag.org/content/349/6250/842},
}

@article{choi_exploring_2016,
  author =        {Choi, Jae-yoon and Hild, Sebastian and
                   Zeiher, Johannes and Schauß, Peter and
                   Rubio-Abadal, Antonio and Yefsah, Tarik and
                   Khemani, Vedika and Huse, David A. and
                   Bloch, Immanuel and Gross, Christian},
  journal =       {Science},
  pages =         {1547--1552},
  title =         {Exploring the many-body localization transition in
                   two dimensions},
  volume =        {352},
  year =          {2016},
  doi =           {10.1126/science.aaf8834},
  url =           {https://science.sciencemag.org/content/352/6293/1547},
}

@misc{hur_stability_2025,
      title={Stability of many-body localization in two dimensions}, 
      author={Junhyeok Hur and Joey Li and Byungjin Lee and Kiryang Kwon and Minseok Kim and Samgyu Hwang and Sumin Kim and Yong Soo Yu and Amos Chan and Thorsten Wahl and Jae-yoon Choi},
      year={2025},
      eprint={2508.20699},
      archivePrefix={arXiv},
      primaryClass={cond-mat.quant-gas},
      url={https://arxiv.org/abs/2508.20699}, 
}

@misc{li_manybody_2025,
      title={Many-body delocalization with a two-dimensional 70-qubit superconducting quantum simulator}, 
      author={Tian-Ming Li and Zheng-Hang Sun and Yun-Hao Shi and Zhen-Ting Bao and Yong-Yi Wang and Jia-Chi Zhang and Yu Liu and Cheng-Lin Deng and Yi-Han Yu and Zheng-He Liu and Chi-Tong Chen and Li Li and Hao Li and Hao-Tian Liu and Si-Yun Zhou and Zhen-Yu Peng and Yan-Jun Liu and Ziting Wang and Yue-Shan Xu and Kui Zhao and Yang He and Da'er Feng and Jia-Cheng Song and Cai-Ping Fang and Junrui Deng and Mingyu Xu and Yu-Tao Chen and Bozhen zhou and Gui-Han Liang and Zhong-Cheng Xiang and Guangming Xue and Dongning Zheng and Kaixuan Huang and Zheng-An Wang and Haifeng Yu and Piotr Sierant and Kai Xu and Heng Fan},
      year={2025},
      eprint={2507.16882},
      archivePrefix={arXiv},
      primaryClass={quant-ph},
      url={https://arxiv.org/abs/2507.16882}, 
}

@article{bordia_periodically_2017,
  title={Periodically driving a many-body localized quantum system},
  author={Bordia, Pranjal and L{\"u}schen, Henrik and Schneider, Ulrich and Knap, Michael and Bloch, Immanuel},
  journal={Nature Physics},
  volume={13},
  number={5},
  pages={460--464},
  year={2017},
  publisher={Nature Publishing Group UK, London},
  url={https://www.nature.com/articles/nphys4020}
}

@article{luschen_observation_2017,
  author =        {L\"uschen, Henrik P. and Bordia, Pranjal and
                   Scherg, Sebastian and Alet, Fabien and Altman, Ehud and
                   Schneider, Ulrich and Bloch, Immanuel},
  journal =       {Phys. Rev. Lett.},
  month =         dec,
  number =        {26},
  pages =         {260401},
  title =         {Observation of {Slow} {Dynamics} near the
                   {Many}-{Body} {Localization} {Transition} in
                   {One}-{Dimensional} {Quasiperiodic} {Systems}},
  volume =        {119},
  year =          {2017},
  doi =           {10.1103/PhysRevLett.119.260401},
  url =           {https://link.aps.org/doi/10.1103/PhysRevLett.119.260401},
}

@misc{lunkin_multifractal_2026,
      title={Multifractal and Glassy Signatures of Non-Ergodic 2D Quantum Dynamics}, 
      author={Aleksey Lunkin and Nicole S. Ticea and Michael T. Solomon and Riccardo Andreoni and Shashwat Kumar and Connie Miao and Jaehong Choi and Mohammed Alghadeer and Ilya Drozdov and Dmitry Abanin and Amira Abbas and Rajeev Acharya and Laleh Beni and Georg Aigeldinger and Ross Alcaraz and Sayra Alcaraz and Markus Ansmann and Frank Arute and Kunal Arya and Walt Askew and Nikita Astrakhantsev and Juan Atalaya and Ryan Babbush and Brian Ballard and Joseph C. Bardin and Hector Bates and Andreas Bengtsson and Majid Karimi and Alexander Bilmes and Simon Bilodeau and Felix Borjans and Alexandre Bourassa and Jenna Bovaird and Dylan Bowers and Leon Brill and Peter Brooks and Michael Broughton and David A. Browne and Brett Buchea and Bob B. Buckley and Tim Burger and Brian Burkett and Nicholas Bushnell and Jamal Busnaina and Anthony Cabrera and Juan Campero and Hung-Shen Chang and Silas Chen and Zijun Chen and Ben Chiaro and Liang-Ying Chih and Agnetta Y. Cleland and Bryan Cochrane and Matt Cockrell and Josh Cogan and Paul Conner and Harold Cook and Rodrigo G. Cortiñas and William Courtney and Alexander L. Crook and Ben Curtin and Martin Damyanov and Sayan Das and Dripto M. Debroy and Sean Demura and Paul Donohoe and Andrew Dunsworth and Valerie Ehimhen and Alec Eickbusch and Aviv Moshe Elbag and Lior Ella and Mahmoud Elzouka and David Enriquez and Catherine Erickson and Lara Faoro and Vinicius S. Ferreira and Marcos Flores and Leslie Burgos and Sam Fontes and Ebrahim Forati and Jeremiah Ford and Brooks Foxen and Masaya Fukami and Alan Wing Fung and Lenny Fuste and Suhas Ganjam and Gonzalo Garcia and Christopher Garrick and Robert Gasca and Helge Gehring and Robert Geiger and William Giang and Dar Gilboa and James E. Goeders and Edward C. Gonzales and Raja Gosula and Stijn J. Graaf and Alejandro Dau and Dietrich Graumann and Joel Grebel and Alex Greene and Jonathan A. Gross and Jose Guerrero and Loïck Guevel and Tan Ha and Steve Habegger and Tanner Hadick and Ali Hadjikhani and Michael C. Hamilton and Monica Hansen and Matthew P. Harrigan and Sean D. Harrington and Jeanne Hartshorn and Stephen Heslin and Paula Heu and Oscar Higgott and Reno Hiltermann and Jeremy Hilton and Hsin-Yuan Huang and Mike Hucka and Christopher Hudspeth and Ashley Huff and William J. Huggins and Evan Jeffrey and Shaun Jevons and Zhang Jiang and Xiaoxuan Jin and Cody Jones and Chaitali Joshi and Pavol Juhas and Andreas Kabel and Dvir Kafri and Hui Kang and Kiseo Kang and Amir H. Karamlou and Ryan Kaufman and Kostyantyn Kechedzhi and Julian Kelly and Tanuj Khattar and Mostafa Khezri and Seon Kim and Paul V. Klimov and Can M. Knaut and Bryce Kobrin and Alexander N. Korotkov and Fedor Kostritsa and John Mark Kreikebaum and Ryuho Kudo and Ben Kueffler and Arun Kumar and Vladislav D. Kurilovich and Vitali Kutsko and Tiano Lange-Dei and Brandon W. Langley and Pavel Laptev and Kim-Ming Lau and Emma Leavell and Justin Ledford and Joonho Lee and Joy Lee and Kenny Lee and Brian J. Lester and Wendy Leung and Lily Li and Wing Yan Li and Ming Li and Alexander T. Lill and William P. Livingston and Matthew T. Lloyd and Laura Lorenzo and Erik Lucero and Daniel Lundahl and Aaron Lunt and Sid Madhuk and Aniket Maiti and Ashley Maloney and Salvatore Mandrà and Leigh S. Martin and Orion Martin and Eric Mascot and Paul Das and Dmitri Maslov and Melvin Mathews and Cameron Maxfield and Jarrod R. McClean and Matt McEwen and Seneca Meeks and Anthony Megrant and Kevin C. Miao and Zlatko K. Minev and Reza Molavi and Sebastian Molina and Shirin Montazeri and Charles Neill and Michael Newman and Anthony Nguyen and Murray Nguyen and Chia-Hung Ni and Murphy Yuezhen Niu and Logan Oas and William D. Oliver and Raymond Orosco and Kristoffer Ottosson and Alice Pagano and Agustin Paolo and Sherman Peek and David Peterson and Alex Pizzuto and Elias Portoles and Rebecca Potter and Orion Pritchard and Michael Qian and Chris Quintana and Ganesh Ramachandran and Arpit Ranadive and Matthew J. Reagor and Rachel Resnick and David M. Rhodes and Daniel Riley and Gabrielle Roberts and Roberto Rodriguez and Emma Ropes and Lucia B. Rose and Eliott Rosenberg and Emma Rosenfeld and Dario Rosenstock and Elizabeth Rossi and David A. Rower and Robert Salazar and Kannan Sankaragomathi and Murat Can Sarihan and Kevin J. Satzinger and Max Schaefer and Sebastian Schroeder and Henry F. Schurkus and Aria Shahingohar and Michael J. Shearn and Aaron Shorter and Vladimir Shvarts and Volodymyr Sivak and Spencer Small and W. Clarke Smith and David A. Sobel and Barrett Spells and Sofia Springer and George Sterling and Jordan Suchard and Aaron Szasz and Alexander Sztein and Madeline Taylor and Jothi Priyanka Thiruraman and Douglas Thor and Dogan Timucin and Eifu Tomita and Alfredo Torres and M. Mert Torunbalci and Hao Tran and Abeer Vaishnav and Justin Vargas and Sergey Vdovichev and Guifre Vidal and Benjamin Villalonga and Catherine Heidweiller and Meghan Voorhees and Steven Waltman and Jonathan Waltz and Shannon X. Wang and Brayden Ware and James D. Watson and Yonghua Wei and Travis Weidel and Theodore White and Kristi Wong and Bryan W. Woo and Christopher J. Wood and Maddy Woodson and Cheng Xing and Z. Jamie Yao and Ping Yeh and Bicheng Ying and Juhwan Yoo and Noureldin Yosri and Elliot Young and Grayson Young and Adam Zalcman and Ran Zhang and Yaxing Zhang and Ningfeng Zhu and Nicholas Zobrist and Zhenjie Zou and Sergio Boixo and Hartmut Neven and Vadim Smelyanskiy and Trond I. Andersen and Markus Heyl and Marcello Dalmonte and Pedram Roushan and Mikhail V. Feigelman and Lev B. Ioffe},
      year={2026},
      eprint={2601.01309},
      archivePrefix={arXiv},
      primaryClass={quant-ph},
      url={https://arxiv.org/abs/2601.01309}, 
}

@article{roushan_spectroscopic_2017,
  author =        {Roushan, P. and Neill, C. and Tangpanitanon, J. and
                   Bastidas, V. M. and Megrant, A. and Barends, R. and
                   Chen, Y. and Chen, Z. and Chiaro, B. and
                   Dunsworth, A. and Fowler, A. and Foxen, B. and
                   Giustina, M. and Jeffrey, E. and Kelly, J. and
                   Lucero, E. and Mutus, J. and Neeley, M. and
                   Quintana, C. and Sank, D. and Vainsencher, A. and
                   Wenner, J. and White, T. and Neven, H. and
                   Angelakis, D. G. and Martinis, J.},
  journal =       {Science},
  month =         dec,
  number =        {6367},
  pages =         {1175},
  title =         {Spectroscopic signatures of localization with
                   interacting photons in superconducting qubits},
  volume =        {358},
  year =          {2017},
  doi =           {10.1126/science.aao1401},
  url =           {https://www.science.org/doi/full/10.1126/science.aao1401},
}

@article{lukin_probing_2019,
  author =        {Lukin, Alexander and Rispoli, Matthew and
                   Schittko, Robert and Tai, M. Eric and
                   Kaufman, Adam M. and Choi, Soonwon and
                   Khemani, Vedika and Léonard, Julian and
                   Greiner, Markus},
  journal =       {Science},
  month =         apr,
  pages =         {256},
  title =         {Probing entanglement in a many-body-localized system},
  volume =        {364},
  year =          {2019},
  url =           {https://science.sciencemag.org/content/364/6437/256},
}

@article{leonard_probing_2023,
  author =        {Léonard, Julian and Kim, Sooshin and
                   Rispoli, Matthew and Lukin, Alexander and
                   Schittko, Robert and Kwan, Joyce and Demler, Eugene and
                   Sels, Dries and Greiner, Markus},
  journal =       {Nature Physics},
  month =         jan,
  pages =         {481},
  title =         {Probing the onset of quantum avalanches in a
                   many-body localized system},
  volume =        {19},
  year =          {2023},
  url =           {https://doi.org/10.1038/s41567-022-01887-3},
}

@article{de_roeck_stability_2017,
  author =        {De Roeck, Wojciech and Huveneers, François},
  journal =       {Phys. Rev. B},
  month =         apr,
  number =        {15},
  pages =         {155129},
  title =         {Stability and instability towards delocalization in
                   many-body localization systems},
  volume =        {95},
  year =          {2017},
  doi =           {10.1103/PhysRevB.95.155129},
  url =           {https://link.aps.org/doi/10.1103/PhysRevB.95.155129},
}

@article{thiery_many-body_2018,
  author =        {Thiery, Thimothée and Huveneers, François and
                   M\"uller, Markus and De Roeck, Wojciech},
  journal =       {Phys. Rev. Lett.},
  month =         oct,
  number =        {14},
  pages =         {140601},
  title =         {Many-{Body} {Delocalization} as a {Quantum}
                   {Avalanche}},
  volume =        {121},
  year =          {2018},
  doi =           {10.1103/PhysRevLett.121.140601},
  url =           {https://link.aps.org/doi/10.1103/PhysRevLett.121.140601},
}

@article{villalonga_eigenstates_2020,
  author =        {Villalonga, Benjamin and Clark, Bryan K},
  journal =       {arXiv:2005.13558},
  title =         {Eigenstates hybridize on all length scales at the
                   many-body localization transition},
  year =          {2020},
  url =           {https://doi.org/10.48550/arXiv.2005.13558},
}

@article{garratt_local_2021,
  author =        {Garratt, S. J. and Roy, Sthitadhi and Chalker, J. T.},
  journal =       {Phys. Rev. B},
  month =         nov,
  number =        {18},
  pages =         {184203},
  title =         {Local resonances and parametric level dynamics in the
                   many-body localized phase},
  volume =        {104},
  year =          {2021},
  doi =           {10.1103/PhysRevB.104.184203},
  url =           {https://link.aps.org/doi/10.1103/PhysRevB.104.184203},
}

@article{garratt_resonant_2022,
  author =        {Garratt, Samuel J. and Roy, Sthitadhi},
  journal =       {Phys. Rev. B},
  month =         {Aug},
  pages =         {054309},
  publisher =     {American Physical Society},
  title =         {Resonant energy scales and local observables in the
                   many-body localized phase},
  volume =        {106},
  year =          {2022},
  doi =           {10.1103/PhysRevB.106.054309},
  url =           {https://link.aps.org/doi/10.1103/PhysRevB.106.054309},
}

@article{crowley_constructive_2022,
  author =        {Philip J D Crowley and Anushya Chandran},
  journal =       {SciPost Phys.},
  pages =         {201},
  publisher =     {SciPost},
  title =         {{A constructive theory of the numerically accessible
                   many-body localized to thermal crossover}},
  volume =        {12},
  year =          {2022},
  doi =           {10.21468/SciPostPhys.12.6.201},
  url =           {https://scipost.org/10.21468/SciPostPhys.12.6.201},
}

@article{long_phenomenology_2023,
  author =        {Long, David M. and Crowley, Philip J. D. and
                   Khemani, Vedika and Chandran, Anushya},
  journal =       {Phys. Rev. Lett.},
  month =         {Sep},
  pages =         {106301},
  publisher =     {American Physical Society},
  title =         {Phenomenology of the Prethermal Many-Body Localized
                   Regime},
  volume =        {131},
  year =          {2023},
  doi =           {10.1103/PhysRevLett.131.106301},
  url =           {https://link.aps.org/doi/10.1103/PhysRevLett.131.106301},
}

@article{deutsch_quantum_1991,
  author =        {Deutsch, J. M.},
  journal =       {Phys. Rev. A},
  month =         feb,
  number =        {4},
  pages =         {2046--2049},
  title =         {Quantum statistical mechanics in a closed system},
  volume =        {43},
  year =          {1991},
  doi =           {10.1103/PhysRevA.43.2046},
  url =           {http://link.aps.org/doi/10.1103/PhysRevA.43.2046},
}

@article{srednicki_chaos_1994,
  author =        {Srednicki, Mark},
  journal =       {Phys. Rev. E},
  month =         aug,
  number =        {2},
  pages =         {888--901},
  title =         {Chaos and quantum thermalization},
  volume =        {50},
  year =          {1994},
  doi =           {10.1103/PhysRevE.50.888},
  url =           {http://link.aps.org/doi/10.1103/PhysRevE.50.888},
}

@article{srednicki_approach_1999,
	title = {The approach to thermal equilibrium in quantized chaotic systems},
	volume = {32},
	issn = {0305-4470},
	url = {https://doi.org/10.1088%2F0305-4470%2F32%2F7%2F007},
	doi = {10.1088/0305-4470/32/7/007},
	number = {7},
	urldate = {2019-09-16},
	journal = {J.  Phys. A},
	author = {Srednicki, Mark},
	month = jan,
	year = {1999},
	pages = {1163--1175}
}

@article{polkovnikov_colloquium_2011,
	title = {Colloquium: {Nonequilibrium} dynamics of closed interacting quantum systems},
	volume = {83},
	shorttitle = {Colloquium},
	url = {https://link.aps.org/doi/10.1103/RevModPhys.83.863},
	doi = {10.1103/RevModPhys.83.863},
	number = {3},
	urldate = {2019-09-16},
	journal = {Rev.  Mod. Phys.},
	author = {Polkovnikov, Anatoli and Sengupta, Krishnendu and Silva, Alessandro and Vengalattore, Mukund},
	month = aug,
	year = {2011},
	pages = {863--883}
}

@article{rigol_thermalization_2008,
  author =        {Rigol, Marcos and Dunjko, Vanja and Olshanii, Maxim},
  journal =       {Nature},
  month =         apr,
  number =        {7189},
  pages =         {854},
  title =         {Thermalization and its mechanism for generic isolated
                   quantum systems},
  volume =        {452},
  year =          {2008},
  url =           {http://www.nature.com/nature/journal/v452/n7189/abs/nature06838.html},
}

@article{gopalakrishnan_low_2015,
  author =        {Gopalakrishnan, Sarang and M\"uller, Markus and
                   Khemani, Vedika and Knap, Michael and Demler, Eugene and
                   Huse, David A.},
  journal =       {Phys. Rev. B},
  month =         {Sep},
  pages =         {104202},
  publisher =     {American Physical Society},
  title =         {Low-frequency conductivity in many-body localized
                   systems},
  volume =        {92},
  year =          {2015},
  doi =           {10.1103/PhysRevB.92.104202},
  url =           {https://link.aps.org/doi/10.1103/PhysRevB.92.104202},
}

@article{roy_fock-space_2020,
  author =        {Roy, Sthitadhi and Logan, David E.},
  journal =       {Phys. Rev. B},
  month =         apr,
  number =        {13},
  pages =         {134202},
  title =         {Fock-space correlations and the origins of many-body
                   localization},
  volume =        {101},
  year =          {2020},
  doi =           {10.1103/PhysRevB.101.134202},
  url =           {https://link.aps.org/doi/10.1103/PhysRevB.101.134202},
}

@misc{saha2026statisticsfockspacecorrelationlengths,
      title={Statistics of Fock-space correlation lengths in the many-body localised phase}, 
      author={Bibek Saha and David E. Logan and Sthitadhi Roy},
      year={2026},
      eprint={2611.17306},
      archivePrefix={arXiv},
      primaryClass={cond-mat.dis-nn},
      url={https://arxiv.org/abs/2611.17306}, 
}

@article{chiaro_direct_2022,
  title = {Direct measurement of nonlocal interactions in the many-body localized phase},
  author = {Chiaro, B. and others},
  journal = {Phys. Rev. Res.},
  volume = {4},
  issue = {1},
  pages = {013148},
  numpages = {9},
  year = {2022},
  month = {Feb},
  publisher = {American Physical Society},
  doi = {10.1103/PhysRevResearch.4.013148},
  url = {https://link.aps.org/doi/10.1103/PhysRevResearch.4.013148}
}

@article{prasad_initial_2022,
  title = {Initial state dependent dynamics across the many-body localization transition},
  author = {Prasad, Yogeshwar and Garg, Arti},
  journal = {Phys. Rev. B},
  volume = {105},
  issue = {21},
  pages = {214202},
  numpages = {13},
  year = {2022},
  month = {Jun},
  publisher = {American Physical Society},
  doi = {10.1103/PhysRevB.105.214202},
  url = {https://link.aps.org/doi/10.1103/PhysRevB.105.214202}
}

@article{Imbrie_2016,
  author       = {Imbrie, John Z.},
  title        = {On Many-Body Localization for Quantum Spin Chains},
  journal      = {Journal of Statistical Physics},
  volume       = {163},
  number       = {5},
  pages        = {998--1048},
  year         = {2016},
  doi          = {10.1007/s10955-016-1508-x},
  url          = {https://doi.org/10.1007/s10955-016-1508-x}
}

@article{Vosk_rsrg_PRL_2013,
  title = {Many-Body Localization in One Dimension as a Dynamical Renormalization Group Fixed Point},
  author = {Vosk, Ronen and Altman, Ehud},
  journal = {Phys. Rev. Lett.},
  volume = {110},
  issue = {6},
  pages = {067204},
  numpages = {5},
  year = {2013},
  month = {Feb},
  publisher = {American Physical Society},
  doi = {10.1103/PhysRevLett.110.067204},
  url = {https://link.aps.org/doi/10.1103/PhysRevLett.110.067204}
}

@article{Luitz_slow_PRB_2016,
  title = {Extended slow dynamical regime close to the many-body localization transition},
  author = {Luitz, David J. and Laflorencie, Nicolas and Alet, Fabien},
  journal = {Phys. Rev. B},
  volume = {93},
  issue = {6},
  pages = {060201},
  numpages = {5},
  year = {2016},
  month = {Feb},
  publisher = {American Physical Society},
  doi = {10.1103/PhysRevB.93.060201},
  url = {https://link.aps.org/doi/10.1103/PhysRevB.93.060201}
}

@article{Agarwal_griffiths_PRL_2015,
  title = {Anomalous Diffusion and Griffiths Effects Near the Many-Body Localization Transition},
  author = {Agarwal, Kartiek and Gopalakrishnan, Sarang and Knap, Michael and M\"uller, Markus and Demler, Eugene},
  journal = {Phys. Rev. Lett.},
  volume = {114},
  issue = {16},
  pages = {160401},
  numpages = {6},
  year = {2015},
  month = {Apr},
  publisher = {American Physical Society},
  doi = {10.1103/PhysRevLett.114.160401},
  url = {https://link.aps.org/doi/10.1103/PhysRevLett.114.160401}
}

@article{Znidaric_subdiff_PRL_2016,
  title = {Diffusive and Subdiffusive Spin Transport in the Ergodic Phase of a Many-Body Localizable System},
  author = {\ifmmode \check{Z}\else \v{Z}\fi{}nidari\ifmmode \check{c}\else \v{c}\fi{}, Marko and Scardicchio, Antonello and Varma, Vipin Kerala},
  journal = {Phys. Rev. Lett.},
  volume = {117},
  issue = {4},
  pages = {040601},
  numpages = {6},
  year = {2016},
  month = {Jul},
  publisher = {American Physical Society},
  doi = {10.1103/PhysRevLett.117.040601},
  url = {https://link.aps.org/doi/10.1103/PhysRevLett.117.040601}
}

@article{Haldar_slow_PRB2025,
  title = {Kohlrausch regime of slow relaxation and its phenomenology in isolated quantum many-body systems with strong disorder},
  author = {Haldar, Asmi},
  journal = {Phys. Rev. B},
  volume = {111},
  issue = {7},
  pages = {075113},
  numpages = {16},
  year = {2025},
  month = {Feb},
  publisher = {American Physical Society},
  doi = {10.1103/PhysRevB.111.075113},
  url = {https://link.aps.org/doi/10.1103/PhysRevB.111.075113}
}

@article{Bardarson_slow_PRB2019,
  title = {Apparent slow dynamics in the ergodic phase of a driven many-body localized system without extensive conserved quantities},
  author = {Lezama, Tal\'{\i}a L. M. and Bera, Soumya and Bardarson, Jens H.},
  journal = {Phys. Rev. B},
  volume = {99},
  issue = {16},
  pages = {161106},
  numpages = {6},
  year = {2019},
  month = {Apr},
  publisher = {American Physical Society},
  doi = {10.1103/PhysRevB.99.161106},
  url = {https://link.aps.org/doi/10.1103/PhysRevB.99.161106}
}

@article{Roy_Imbrie,
  title = {Fock-space anatomy of eigenstates across the many-body localization transition},
  author = {Roy, Sthitadhi and Logan, David E.},
  journal = {Phys. Rev. B},
  volume = {104},
  issue = {17},
  pages = {174201},
  numpages = {18},
  year = {2021},
  month = {Nov},
  publisher = {American Physical Society},
  doi = {10.1103/PhysRevB.104.174201},
  url = {https://link.aps.org/doi/10.1103/PhysRevB.104.174201}
}

@article{Roy_Krylov,
  title = {Krylov-space anatomy and spread complexity of a disordered quantum spin chain},
  author = {Pain, Bikram and Logan, David E. and Roy, Sthitadhi},
  journal = {Phys. Rev. B},
  volume = {113},
  issue = {21},
  pages = {214205},
  numpages = {15},
  year = {2026},
  month = {Jun},
  publisher = {American Physical Society},
  doi = {10.1103/3xnt-2n8v},
  url = {https://link.aps.org/doi/10.1103/3xnt-2n8v}
}

@article{Pedro_Imbrie,
  title = {Nonstabilizerness Dynamics in Many-Body Localized Systems},
  author = {Falc{\~a}o, Pedro R. Nic{\'a}cio and Sierant, Piotr and Zakrzewski, Jakub and Tirrito, Emanuele},
  journal = {Phys. Rev. Lett.},
  volume = {135},
  issue = {24},
  pages = {240404},
  numpages = {11},
  year = {2025},
  month = {Dec},
  publisher = {American Physical Society},
  doi = {10.1103/xfp5-hhs4},
  url = {https://link.aps.org/doi/10.1103/xfp5-hhs4}
}

@article{Roy_Imbrie2,
  title = {Probability transport on the Fock space of a disordered quantum spin chain},
  author = {Creed, Isabel and Logan, David E. and Roy, Sthitadhi},
  journal = {Phys. Rev. B},
  volume = {107},
  issue = {9},
  pages = {094206},
  numpages = {19},
  year = {2023},
  month = {Mar},
  publisher = {American Physical Society},
  doi = {10.1103/PhysRevB.107.094206},
  url = {https://link.aps.org/doi/10.1103/PhysRevB.107.094206}
}

@article{TalEzer1984,
  author  = {Tal-Ezer, Hillel and Kosloff, Ronnie},
  title   = {An Accurate and Efficient Scheme for Propagating the Time-Dependent Schr{\"o}dinger Equation},
  journal = {The Journal of Chemical Physics},
  volume  = {81},
  number  = {9},
  pages   = {3967--3971},
  year    = {1984},
  month   = nov,
  doi     = {10.1063/1.448136},
  url     = {https://doi.org/10.1063/1.448136}
}

@book{Fehske2008Computational,
  editor    = {Fehske, Holger and Schneider, Ralf and Wei{\ss}e, Alexander},
  title     = {Computational Many-Particle Physics},
  series    = {Lecture Notes in Physics},
  volume    = {739},
  publisher = {Springer},
  address   = {Berlin, Heidelberg},
  year      = {2008},
  edition   = {1},
  pages     = {XV, 780},
  isbn      = {978-3-540-74686-7},
  doi       = {10.1007/978-3-540-74686-7},
  url       = {https://doi.org/10.1007/978-3-540-74686-7}
}

@article{Piotr_Floquet,
  title = {Stability of many-body localization in Floquet systems},
  author = {Sierant, Piotr and Lewenstein, Maciej and Scardicchio, Antonello and Zakrzewski, Jakub},
  journal = {Phys. Rev. B},
  volume = {107},
  issue = {11},
  pages = {115132},
  numpages = {16},
  year = {2023},
  month = {Mar},
  publisher = {American Physical Society},
  doi = {10.1103/PhysRevB.107.115132},
  url = {https://link.aps.org/doi/10.1103/PhysRevB.107.115132}
}

@misc{vanoni_resonance_2026,
      title={Resonance Proliferation Across Localization Transitions}, 
      author={Carlo Vanoni and David M. Long and Anushya Chandran},
      year={2026},
      eprint={2605.05445},
      archivePrefix={arXiv},
      url={https://arxiv.org/abs/2605.05445}, 
}

@article{luitz_absence_2020,
  title = {Absence of slow particle transport in the many-body localized phase},
  author = {Luitz, David J. and Bar Lev, Yevgeny},
  journal = {Phys. Rev. B},
  volume = {102},
  issue = {10},
  pages = {100202(R)},
  numpages = {6},
  year = {2020},
  month = {Sep},
  publisher = {American Physical Society},
  doi = {10.1103/PhysRevB.102.100202},
  url = {https://link.aps.org/doi/10.1103/PhysRevB.102.100202}
}

@article{agarwal_rare_2017,
  author  = {Agarwal, Kartiek and Altman, Ehud and Demler, Eugene and Gopalakrishnan, Sarang and Huse, David A. and Knap, Michael},
  title   = {Rare-region effects and dynamics near the many-body localization transition},
  journal = {Annalen der Physik}, volume = {529}, pages = {1600326}, year = {2017},
  doi     = {10.1002/andp.201600326}
}

@article{luitz_long_2016,
  author  = {Luitz, David J.},
  title   = {Long tail distributions near the many-body localization transition},
  journal = {Phys. Rev. B}, volume = {93}, pages = {134201}, year = {2016},
  doi     = {10.1103/PhysRevB.93.134201}
}

@article{mierzejewski_universal_2016,
  author  = {Mierzejewski, M. and Herbrych, J. and Prelov\v{s}ek, P.},
  title   = {Universal dynamics of density correlations at the transition to the many-body localized state},
  journal = {Phys. Rev. B}, volume = {94}, pages = {224207}, year = {2016},
  doi     = {10.1103/PhysRevB.94.224207}
}

@article{bera_density_2017,
  author  = {Bera, Soumya and De Tomasi, Giuseppe and Weiner, Felix and Evers, Ferdinand},
  title   = {Density Propagator for Many-Body Localization: Finite-Size Effects, Transient Subdiffusion, and Exponential Decay},
  journal = {Phys. Rev. Lett.}, volume = {118}, pages = {196801}, year = {2017},
  doi     = {10.1103/PhysRevLett.118.196801}
}

@article{schulz_energy_2018,
  author  = {Schulz, M. and Taylor, S. R. and Hooley, C. A. and Scardicchio, A.},
  title   = {Energy transport in a disordered spin chain with broken {U(1)} symmetry: Diffusion, subdiffusion, and many-body localization},
  journal = {Phys. Rev. B}, volume = {98}, pages = {180201(R)}, year = {2018},
  doi     = {10.1103/PhysRevB.98.180201}
}

@article{schiulaz_thouless_2019,
  author  = {Schiulaz, Mauro and Torres-Herrera, E. Jonathan and Santos, Lea F.},
  title   = {Thouless and relaxation time scales in many-body quantum systems},
  journal = {Phys. Rev. B}, volume = {99}, pages = {174313}, year = {2019},
  doi     = {10.1103/PhysRevB.99.174313}
}

@article{serbyn_thouless_2017,
  author  = {Serbyn, Maksym and Papi\'c, Z. and Abanin, Dmitry A.},
  title   = {Thouless energy and multifractality across the many-body localization transition},
  journal = {Phys. Rev. B}, volume = {96}, pages = {104201}, year = {2017},
  doi     = {10.1103/PhysRevB.96.104201}
}

@article{bera_inhomogeneous_2024,
  author  = {Bera, Soumya and Modak, Ishita and Moessner, Roderich},
  title   = {Inhomogeneous {F}loquet thermalization},
  journal = {Phys. Rev. B}, volume = {109}, pages = {224206}, year = {2024},
  doi     = {10.1103/PhysRevB.109.224206}
}

@article{bordia_probing_2017,
  author  = {Bordia, Pranjal and L\"uschen, Henrik and Scherg, Sebastian and Gopalakrishnan, Sarang and Knap, Michael and Schneider, Ulrich and Bloch, Immanuel},
  title   = {Probing Slow Relaxation and Many-Body Localization in Two-Dimensional Quasiperiodic Systems},
  journal = {Phys. Rev. X}, volume = {7}, pages = {041047}, year = {2017},
  doi     = {10.1103/PhysRevX.7.041047}
}

@article{roy_exact_2019,
  author  = {Roy, Sthitadhi and Logan, David E. and Chalker, J. T.},
  title   = {Exact solution of a percolation analog for the many-body localization transition},
  journal = {Phys. Rev. B}, volume = {99}, pages = {220201}, year = {2019},
  doi     = {10.1103/PhysRevB.99.220201}}

@article{roy_fock-space_2025,
  author  = {Roy, Sthitadhi and Logan, David E.},
  title   = {The {Fock}-space landscape of many-body localisation},
  journal = {J. Phys.: Condens. Matter}, volume = {37}, pages = {073003}, year = {2025},
  doi     = {10.1088/1361-648X/ad94c3}}

@article{kosloff_time-dependent_1988,
  author  = {Kosloff, Ronnie},
  title   = {Time-dependent quantum-mechanical methods for molecular dynamics},
  journal = {J. Phys. Chem.},
  volume  = {92},
  pages   = {2087},
  year    = {1988}
}

@article{leforestier_comparison_1991,
  author  = {Leforestier, C. and others},
  title   = {A comparison of different propagation schemes for the time dependent {Schr\"odinger} equation},
  journal = {J. Comput. Phys.},
  volume  = {94},
  pages   = {59},
  year    = {1991}
}

@article{kosloff_propagation_1994,
  author  = {Kosloff, Ronnie},
  title   = {Propagation methods for quantum molecular dynamics},
  journal = {Annu. Rev. Phys. Chem.},
  volume  = {45},
  pages   = {145},
  year    = {1994}
}

@article{weisse_kernel_2006,
  author  = {Wei{\ss}e, Alexander and Wellein, Gerhard and Alvermann, Andreas and Fehske, Holger},
  title   = {The kernel polynomial method},
  journal = {Rev. Mod. Phys.},
  volume  = {78},
  pages   = {275},
  year    = {2006}
}

@article{park_light_1986,
  author  = {Park, Tae Jun and Light, J. C.},
  title   = {Unitary quantum time evolution by iterative {Lanczos} reduction},
  journal = {J. Chem. Phys.},
  volume  = {85},
  pages   = {5870},
  year    = {1986}
}

@article{hochbruck_lubich_1997,
  author  = {Hochbruck, Marlis and Lubich, Christian},
  title   = {On {Krylov} subspace approximations to the matrix exponential operator},
  journal = {SIAM J. Numer. Anal.},
  volume  = {34},
  pages   = {1911},
  year    = {1997}
}

@article{sidje_expokit_1998,
  author  = {Sidje, Roger B.},
  title   = {Expokit: a software package for computing matrix exponentials},
  journal = {ACM Trans. Math. Softw.},
  volume  = {24},
  pages   = {130},
  year    = {1998}
}

@article{Artiaco_heterogeneity_PRB2022,
  title = {Spatiotemporal heterogeneity of entanglement in many-body localized systems},
  author = {Artiaco, Claudia and Balducci, Federico and Heyl, Markus and Russomanno, Angelo and Scardicchio, Antonello},
  journal = {Phys. Rev. B},
  volume = {105},
  issue = {18},
  pages = {184203},
  year = {2022},
  doi = {10.1103/PhysRevB.105.184203},
  eprint = {2108.05594},
  archivePrefix = {arXiv}
}
